\documentclass[journal,onecolumn, 
twoside]{IEEEtran}
\normalsize
\ifCLASSINFOpdf
\else
\fi
\usepackage{setspace}
\usepackage{color}
\usepackage{cite}
\usepackage{amsmath}
\usepackage{amsfonts}
\usepackage{amssymb}
\usepackage{amsthm}
\usepackage{tikz}
\usepackage{cases}
\usepackage{bm}
\usepackage{graphicx}
\graphicspath{{../}}
\DeclareGraphicsExtensions{.pdf}
\usepackage[caption=true,font=footnotesize]{subfig}
\usepackage{multirow}
\usepackage{makecell}
\usepackage{mathdots}
\usepackage{booktabs}
\usepackage{url}
\usepackage{bm}
\usepackage{xtab}
\usepackage{pifont}
\usepackage{array}
\usepackage{algorithm}
\usepackage{algorithmic}
\usepackage{enumerate}
\usetikzlibrary{arrows}
\usepackage{caption}

\allowdisplaybreaks[4]
\usepackage[colorlinks,
linkcolor=blue,
anchorcolor=blue,
citecolor=blue]{hyperref}
\theoremstyle{plain}

\newtheorem{theorem}{Theorem}[section]
\newtheorem{lemma}[theorem]{Lemma}

\newtheorem{definition}[theorem]{Definition}
\newtheorem{corollary}[theorem]{Corollary}
\theoremstyle{definition}
\newtheorem{example}{Example}

\newtheorem{remark}{Remark}

\begin{document}
	
\title{Euclidean self-orthogonality and weight distributions of twisted generalized Roth–Lempel codes}
\author{Weirong Meng, Fang-Wei Fu
\thanks{Weirong Meng and Fang-Wei Fu are with the Chern Institute of Mathematics and LPMC, Nankai University, Tianjin 300071, China (emails: mwr@mail.nankai.edu.cn, fwfu@nankai.edu.cn).}
\thanks{This research is supported by the National Key Research and Development Program of China (Grant No. 2022YFA1005000), the National Natural Science Foundation of China (Grant No. 62371259), the Fundamental Research Funds for the Central Universities of China (Nankai University), and the Nankai Zhide Foundation.
\textit{ }}
\thanks{ }}
	
	
\maketitle
\begin{abstract}
Non-GRS MDS codes are maximum distance separable (MDS) codes that are not monomially equivalent to generalized Reed–Solomon (GRS) codes, and they play an important role in communications and cryptography. Roth–Lempel (RL) codes and generalized Roth–Lempel (GRL) codes provide a classical approach to constructing these codes. In this paper, we introduce twists to the evaluation polynomial space of GRL codes, yielding twisted generalized Roth–Lempel (TGRL) codes. First, we determine the  parity-check matrix for TGRL codes and show that both the TGRL codes and their dual codes are MDS, AMDS, or AAMDS when $l=k-2$ or $l=k-1$. 
Furthermore, we prove that for $0\leq l\leq k-1$, TGRL codes are Euclidean self-orthogonal only if $l=k-2$. In this case, we establish a necessary and sufficient condition for TGRL codes to be Euclidean self-orthogonal and construct several families of MDS Euclidean  self-orthogonal codes with lengths up to $\sqrt{q}+2$. This necessary and sufficient condition for self-orthogonality shows that Roth–Lempel codes cannot be Euclidean self-orthogonal, whereas suitably chosen twists yield codes with this property.
Thus, for $l=k-2$, we further investigate the NMDS property of these codes and transform the necessary and sufficient condition for them to be NMDS into an existence problem for subsets of $\mathbb{F}_q$. If no such subset exists, then the corresponding TGRL code is MDS. Based on the Li–Wan distinct coordinate sieve and exponential sums, we explicitly determine the weight distributions of the TGRL codes.	
	\end{abstract}
	
	
\section{Introduction}
Throughout this paper, let $\mathbb{F}_q$ denote the finite field of size $q$, where $q=p^m$ is a prime power. We denote the multiplicative group of $\mathbb{F}_q$ by $\mathbb{F}_q^{*}$. 
For an $[n,k,d]$ linear code $C$, the Singleton defect of $C$ is defined as $S(C)=n-k+1-d$. If $C$ attains the well-known Singleton bound, i.e., $S(C)=0$, then $C$ is called a maximum distance separable (MDS) code. Moreover, $C$ is called an almost-MDS (AMDS) code if $S(C)=1$, a near-MDS (NMDS) code if $S(C)=S(C^{\perp})=1$, and an almost-MDS (AAMDS) code if $S(C)=2$ \cite{HeB-LiaoQY-2023}. The Euclidean dual code of $C$ is defined as 
$$C^{\perp}=\{\mathbf{y}\in\mathbb{F}_q^n:\langle\mathbf{x},\mathbf{y}\rangle=0, \quad\forall \mathbf{x}\in C\},$$
where $\langle\mathbf{x},\mathbf{y}\rangle=\sum\limits_{i=1}^nx_iy_i$ for $\mathbf{x}=(x_1,\dots,x_n)$ and $\mathbf{y}=(y_1,\dots,y_n)\in\mathbb{F}_q^n$. Moreover, $C$ is called a Euclidean self-orthogonal code if $C\subseteq C^{\perp}$, and a Euclidean self-dual code if $C=C^{\perp}$.
	
Both MDS and NMDS codes have been widely studied due to their close connections with finite geometry and combinatorics\cite{DS-1995} , \cite{LI-RA-2015}, as well as their important applications in distributed storage systems\cite{VRC-CH-2011}, informed source and index coding problems\cite{TA-RB-2018}, and secret sharing schemes\cite{SDE-VZ-2018, ZWXL-2009}. Furthermore, generalized Reed--Solomon (GRS) codes are a class of MDS codes
and have wide applications in practice.
In coding theory, MDS codes which are not monomially equivalent to GRS codes are called non-GRS MDS codes. Because non-GRS MDS codes can resist the Wieschebrink and Sidelnikov--Shestakov attacks \cite{BeelenP-2018},\cite{LavauzelleJ-2020}, their construction and characterization have attracted considerable research interest. 
	
Inspired by twisted Gabidulin codes, one approach to constructing non-GRS MDS codes is to modify the evaluation polynomial space of GRS codes. In 2017, Beelen et al. \cite{PB-SP-2017} introduced twisted GRS (TGRS) codes and characterized the conditions under which a TGRS code is MDS. In \cite{BeelenP-2018}, Beelen et al. further generalized TGRS codes by adding multiple twists and analyzed their duals.
Following these work, much research has investigated the structures and properties of TGRS codes, including their MDS and NMDS properties, as well as self-orthogonal and self-dual conditions \cite{HD-YQ-2022, SuiJ-YueQ-2022, SJ-ZX-2022, LiuH-LiuS-2021, WuY-2021, GH-ZJ-2024, HuZ-2025}.
Beyond modifying the evaluation polynomial spaces, non-GRS MDS codes have also been constructed via matrix operations on GRS generator matrices, such as 
appending columns \cite{HB-LQY-2024, ZhuC-LiaoQY-2023, LiY-ZhuSX-2025}, deleting a row  \cite{HanD-ZhangH-2023}, or simultaneously appending a column and deleting a row\cite{LiY-ZhuS-2024}.
Specifically, Roth and Lempel  \cite{Roth-Lempel-1989} constructed a classical family of non-GRS MDS codes by appending two suitably chosen columns to the generator matrix of a Reed--Solomon (RS) code,
yielding a generator matrix of the form
$$
\left(
\begin{array}{c|c}
	\multirow{2}{*}{$G_{\mathrm{RS}}$} & O \\
	& A_\delta
\end{array}
\right)_{k \times(n+2)},
$$
where $G_{\mathrm{RS}}$ is the generator matrix of the RS code, and $A_{\delta}=\begin{pmatrix}0&1\\1&\delta\end{pmatrix}$ with $\delta\in\mathbb{F}_q$.
Han and Fan investigated the NMDS case for $\delta=0$ in \cite{HD-FC-2023}. Furthermore, Xu and Zhou investigated the NMDS case for $\delta\neq0$ and determined their weight distributions\cite{XHL-ZHY-2026}. 

There are two natural ways to generalize the classical RL construction. The first is to replace the fixed matrix $A_{\delta}$ in the extension block with an arbitrary nonsingular matrix, which yields generalized Roth--Lempel (GRL) codes\cite{Li-Jiang-Liu-2025}. Li, Jiang, and Liu \cite{Li-Jiang-Liu-2025}  established necessary and sufficient conditions for GRL codes to be MDS and self-dual, where self-duality  requires $q \equiv 1 \pmod 4$. Later, Liang et al. \cite{Liang-Wan-Liao-2026} provided a self-duality criterion for GRL codes without this restriction. 
In 2026, Liang and Liao \cite{Liang-Liao-2026-FFA} constructed two classes of NMDS GRL codes. In \cite{Liang-Liao-2026-DM}, Liang and Liao considered the extended GRL (EGRL) codes and established necessary and sufficient condition for these codes or their dual codes to be MDS or AMDS, and then completely determined their weight distribution. Based on GRL codes,  Liang et al. \cite{Liang-Huang-Liao-2026} constructed several Euclidean (Hermitian) linear complementary dual (LCD) codes. In \cite{Wu-Liu-Chen-Zhou-2026}, Wu et al. further investigated the Galois hulls of GRL codes. In particular, Liu et al. \cite{Liu-Wu_Cheng-Zhou-2026} established characterizations of NMDS GRL codes and constructed Hermitian self-orthogonal GRL codes. 
The other way is to replace the matrix $G_{\mathrm{RS}}$ with a generator matrix of a twisted GRS code, which yields the twisted  generalized Roth–Lempel (TGRL) codes introduced in \cite{Lei-Gu-Zhang}. Specifically, Lei et al. obtained the necessary and sufficient conditions for TGRL codes to be MDS or NMDS, and showed that these codes are inequivalent to both RS and RL codes. Recently, Lei et al.~\cite{LeiHY-GuHJ-ZhangJ} investigated the attainable hull dimensions of twisted Roth--Lempel codes with \(\ell=k-2\) and \(\eta\neq 0\) under coordinate rescaling.

Compared with GRL codes, TGRL codes have received considerably less attention in the literature. Motivated by this observation, we further investigate the structural of TGRL codes in this paper. 
\begin{itemize}
	\item We present  the parity-check matrix for TGRL codes, and show that these codes and their dual codes are MDS, AMDS or AAMDS when $l\in\{k-1,k-2\}$. 
	\item For $0\leq l\leq k-1$, we prove that TGRL codes are Euclidean self-orthogonal only if $l=k-2$. In this case, we establish a necessary and sufficient condition for TGRL codes to be Euclidean self-orthogonal and construct several families of MDS Euclidean  self-orthogonal codes with lengths up to $\sqrt{q}+2$. Furthermore, the above necessary and sufficient condition for self-orthogonality shows that the classical RL codes cannot be Euclidean self-orthogonal, whereas suitably chosen twists yield codes with this property.
	\item For $l=k-2$ and $\eta\notin A_k^{\prime}\cup A_{k-1}^{\prime}$, we further investigate the NMDS property of TGRL codes and transforme the necessary and sufficient condition for them to be NMDS into an existence problem for subsets of $\mathbb{F}_q$. If no such subset exists, then the corresponding TGRL code is MDS. 
	\item Furthermore, using the Li–Wan distinct coordinate sieve and exponential sums, we explicitly determine the weight distributions of the TGRL codes.
\end{itemize}

	 
This paper is organized as follows. In Section II, we recall some results on TGRL codes and some necessary lemmas. Section III presents the parity-check matrix for TGRL codes, proves that TGRL codes are Euclidean self-orthogonal only if $l=k-2$, and establish a necessary and sufficient condition for these codes to be Euclidean self-orthogonal. In Section IV, we further investigate the NMDS property of TGRL codes and transforme the necessary and sufficient condition for them to be NMDS into an existence problem for subsets of $\mathbb{F}_q$.
Section V determines the weight distributions of these  NMDS TGRL codes by combining the Li–Wan distinct coordinate sieve with exponential sums.
\section{Preliminaries}
\subsection{Twisted generalized Roth-Lempel codes}
In this subsection, we recall some results about Roth-Lempel codes and twisted generalized Roth-Lempel codes, as well as some necessary lemmas. First, we fix the following notation for convenience. 
	\begin{itemize}
		\item $q=p^m$, where $p$ is a prime and $m$ is a positive integer.
		\item $\boldsymbol{v}=(v_1,v_2,\dots,v_n)$, where $v_i\in\mathbb{F}_q^{*}$ for any $1\leq i\leq n$.
		\item $A=\{\alpha_1,\alpha_2,\dots,\alpha_n\}\subseteq\mathbb{F}_q$, where $\alpha_1,\dots,\alpha_n$ are distinct elements of $\mathbb{F}_q$. 
		\item $\sigma_i(x_1,x_2,\dots,x_n)$ is the $i$-th elementary symmetric function in $n$ variables $x_1,x_2,\dots,x_n$, i.e.,
		$$\sigma_i(x_1,x_2,\dots,x_n)=
		\begin{cases}
			0,& i<0~\text{or}~i>n,\\
			1, & i=0,\\
			\sum\limits_{I\subseteq\{1,2,\dots,n\},|I|=i}\prod\limits_{j\in I}x_j,& 1\leq i\leq n.
		\end{cases}
		$$
		For any set $A=\{\alpha_1,\alpha_2,\dots,\alpha_n\}\subseteq\mathbb{F}_q$, we write $\sigma_i(A)=\sigma_i(\alpha_1,\alpha_2,\dots,\alpha_n)$. 
		\item $A_{k}^{\prime}=\{-\frac{1}{\sigma_2(A_k)}:A_k\subseteq A, |A_k|=k\}$ and $A_{k-1}^{\prime}=\{\frac{1}{\sigma_2(A_{k-1})-\sigma_1(A_{k-1})^2}:A_{k-1}\subseteq A, |A_{k-1}|=k-1\}$. 
	\end{itemize}
	\begin{definition}
		Let $k$ be a positive integer with $3\leq k<n$ and $\delta\in \mathbb{F}_q$. 
		Let $A=\{\alpha_1,\alpha_2,\dots,\alpha_n\}\subseteq\mathbb{F}_q$ and $\boldsymbol{v}=(v_1,v_2,\dots,v_n)\in(\mathbb{F}_q^{*})^n$. An $[n+2,k]$ generalized Roth-Lempel code associated
		with $A$ and $\boldsymbol{v}$ is defined by
		$$\mathrm{GRL}_k(A,\boldsymbol{v},\delta)=\{(v_1f(\alpha_1),v_2f(\alpha_2),\dots,v_nf(\alpha_n),f_{k-1},f_{k-2}+\delta f_{k-1}):\deg{f(x)}\leq k-1\},$$
		where $f_{k-1}$ and $f_{k-2}$ are the coefficients of $x^{k-1}$ and $x^{k-2}$ in $f(x)$, respectively.
	\end{definition}
	
	Let $k$ and $l$ be integers satisfying $k\leq n$ and $0\leq l\leq k-1$. Choose $\eta\in\mathbb{F}_q$. The set of $(k,l,\eta)$-twisted polynomials is defined as 
	$$\mathcal{V}_{k,l,\eta}=\{f(x)=\sum\limits_{i=0}^{k-1}f_ix^i+\eta f_lx^k: f_i\in\mathbb{F}_q, 0\leq i\leq k-1\}.$$
	
	\begin{definition}
		Let $3\leq k<n$ and $0\leq l\leq k-1$ be non-negative integers, and let $\delta,\eta\in \mathbb{F}_q$. 
		Let $A=\{\alpha_1,\alpha_2,\dots,\alpha_n\}\subseteq\mathbb{F}_q$ and $\boldsymbol{v}=(v_1,v_2,\dots,v_n)\in(\mathbb{F}_q^{*})^n$. An $[n+2,k]$ twisted generalized Roth-Lempel code associated
		with $A$ and $\boldsymbol{v}$ is defined by
		$$\mathrm{TGRL}_{k,l}(A,\boldsymbol{v},\delta,\eta)=\{(v_1f(\alpha_1),v_2f(\alpha_2),\dots,v_nf(\alpha_n),f_{k-1},f_{k-2}+\delta f_{k-1}):f(x)\in \mathcal{V}_{k,l,\eta}\},$$
		where $f_{k-1}$ and $f_{k-2}$ are the coefficients of $x^{k-1}$ and $x^{k-2}$ in $f(x)$, respectively.    
	\end{definition}
	\begin{lemma}\cite{SuiJ-YueQ-2022}  \label{Lemma sum}
		Let $A=\{\alpha_1,\alpha_2,\dots,\alpha_n\}\subseteq \mathbb{F}_q$ and $u_i=\prod\limits_{j=1,j\neq i}^n(\alpha_i-\alpha_j)^{-1}$. For any $0\leq m\leq n-1$, we have
		$$\sum_{i=1}^n u_i \alpha_i^{m} =
		\begin{cases} 
			0, &~ \text{if }~ m\leq n-2, \\
			1, & ~\text{if } ~m=n-1 .
		\end{cases}$$ 
		Furthermore, for any $1\leq t\leq n-1$,  define $a_{n-1}^{(t)}=\sum\limits_{i=1}^n u_i \alpha_i^{n-1+t}$. Then
		$$a_{n-1}^{(t)}=\sum\limits_{i=1}^n u_i \alpha_i^{n-1+t}=-\sum_{r=0}^{t-1} \sum_{i+r=t} c_i b_r ,$$
		where $c_i$ is the coefficient of $x^{n-i}$ in $\prod\limits_{i=1}^n(x-\alpha_i)$ and 
		$b_0,b_1,\dots,b_{t-1}$ satisfy
		\begin{equation}
			\begin{pmatrix}
				1 & & & & \\
				c_1 & 1 & & &\\
				c_2 & c_{1} & 1 & &  \\
				\vdots& \vdots& \ddots&\ddots &\\
				c_{t-1} & c_{t-2} & \cdots & c_1 & 1
			\end{pmatrix}
			\begin{pmatrix}
				b_0 \\
				b_1 \\
				b_2 \\
				\vdots \\
				b_{t-1}
			\end{pmatrix}
			=\begin{pmatrix}
				1 \\
				0 \\
				0 \\
				\vdots \\
				0
			\end{pmatrix}.	
			\label{eq: b_i}
		\end{equation}	
	\end{lemma}	
   Let $C$ be an $[n,k,d]$ linear code over $\mathbb{F}_q$, and let  $A_i$ and $A_i^{\perp}$ denote the numbers of codewords of weight $i$ in $C$ and $C^{\perp}$, respectively. We have the following weight distribution formulas for NMDS codes.
   \begin{lemma}\cite{DS-1995} \label{lemma hengdengshi}
   	Let $C$ be an $[n,k,n-k]$ NMDS code over $\mathbb{F}_q$. Then  $C$ and $C^{\perp}$ have the same number of minimum weight codewords, i.e., $A_{k}^{\perp}=A_{n-k}$. Moreover, the weight distributions of $C$ and $C^{\perp}$ are given by
   	$$A_{k+s}^{\perp}=\binom{n}{k+s}\sum\limits_{j=0}^{s-1}(-1)^j\binom{k+s}{j}(q^{s-j}-1)+(-1)^s\binom{n-k}{s}A_k^{\perp}$$ for $1\leq s \leq n-k$, and 
   	$$A_{n-k+s}=\binom{n}{k-s}\sum\limits_{j=0}^{s-1}(-1)^j\binom{n-k+s}{j}(q^{s-j}-1)+(-1)^s\binom{k}{s}A_{n-k}$$ for $1\leq s \leq k$.
   \end{lemma}
	
	We conclude this subsection with the following lemma.
	\begin{lemma}\cite{YanQ-2024}\label{lemma quehang}
		Let $m$ be a fixed positive integer and $I_m=\{0,1, \ldots, m-1\}=\left\{t_1, t_2, \ldots, t_s\right\} \cup$ $\left\{r_1, r_2, \ldots, r_{s^{\prime}}\right\}$ be any partition of $I_m$ with $m=s+s^{\prime}$, $0=t_1<t_2<\cdots<t_s=m-1$ and $r_1<r_2<\cdots<r_{s^{\prime}}$. Then for any $\mathcal{S}=\left\{a_1, a_2, \ldots, a_s\right\} \subseteq \mathbb{F}_q$, it holds that
		$$
		\operatorname{det}\left(\begin{array}{cccc}
			a_1^{t_1} & a_2^{t_1} & \cdots & a_s^{t_1} \\
			a_1^{t_2} & a_2^{t_2} & \cdots & a_s^{t_2} \\
			\vdots & \vdots & \ddots & \vdots \\
			a_1^{t_s} & a_2^{t_s} & \cdots & a_s^{t_s}
		\end{array}\right)=\prod_{1 \leq i<j \leq s}\left(a_j-a_i\right) \cdot \Delta,
		$$
		where $\Delta$ denotes the determinant of the following matrix
		$$
		\left(\begin{array}{cccc}
			\sigma_{s-r_1}(\mathcal{S}) & \sigma_{s-r_2}(\mathcal{S}) & \cdots & \sigma_{s-r_{s^{\prime}}}(\mathcal{S}) \\
			\sigma_{s-r_1+1}(\mathcal{S}) & \sigma_{s-r_2+1}(\mathcal{S}) & \cdots & \sigma_{s-r_{s^{\prime}}+1}(\mathcal{S}) \\
			\vdots & \vdots & \ddots & \vdots \\
			\sigma_{s-r_1+s^{\prime}-1}(\mathcal{S}) & \sigma_{s-r_2+s^{\prime}-1}(\mathcal{S}) & \cdots & \sigma_{s-r_{s^{\prime}}+s^{\prime}-1}(\mathcal{S})
		\end{array}\right).
		$$
	\end{lemma}

	\subsection{Characters and Gaussian sums over finite fields}
	Let $q=p^m$, where $p$ is a prime and $m$ is a positive integer. We denote by $\zeta_{p}$ the primitive $p$-th root of unity. For $b\in \mathbb{F}_q$, an additive characters of $\mathbb{F}_q$ is defined as the homomorphic
	functions $\psi_b$ from $\mathbb{F}_q$ to $\mathbb{C}^{*}$. Furthermore, an additive character can be defined by $$\psi_b(x)=\zeta_p^{Tr(bx)} ,~ x\in\mathbb{F}_q,$$	for each $b\in\mathbb{F}_q$. It follows immediately from the definition that $\psi_b(x)=\psi_1(bx)$.  The characters $\psi_0$ and $\psi_1$ are
	referred to as the trivial additive character and canonical additive character, respectively. For any $c,d\in \mathbb{F}_q$, the orthogonality of additive characters
	is given by 
	$$\frac{1}{q}\sum_{b\in\mathbb{F}_q}\psi_b(c)\overline{\psi_b(d)}=\begin{cases}
		0, & \text{for } c\neq d,\\
		1, & \text{for } c = d,
	\end{cases}$$
	where $\overline{\psi_b(d)}$ denotes the complex conjugate of $\psi_b(d)$.
	
	For $j=0,1\dots, q-2$, the multiplicative characters of $\mathbb{F}_q$ is defined as the homomorphic functions $\chi_j$ from $\mathbb{F}_q^{*}$ to $\mathbb{C}^{*}$ satisfying 
	$$\chi_j(\alpha^k)=\zeta_{q-1}^{jk}, k=0,1,\dots,q-2,$$
	where $\alpha$ is a primitive element of $\mathbb{F}_q$ and $\zeta_{q-1}$ is the primitive $(q-1)$-th root of unity. In particular,  $\chi_0$ is called the canonical multiplicative character.
	For odd $q$, $\chi_{\frac{q-1}{2}}$ is called the quadratic multiplicative character of $\mathbb{F}_q$, respectively. For convenience, we extend each multiplicative character $\chi_j$ to $\mathbb{F}_q$, with the definition $\chi_j(0)=0$. 
	
	Let $\psi$ and $\chi$ be an additive character and a multiplicative character of $\mathbb{F}_q$, respectively. Then the  Gaussian sum over $\mathbb{F}_q$ is defined by
	$$G(\chi,\psi)=\sum\limits_{x\in\mathbb{F}_q^{*}}\chi(x)\psi(x).$$
	In the following, we recall the results on some exponential
	sums used in this paper.
	\begin{lemma}\cite{Lidl-Nie-1996}
		Let $\mathbb{F}_q$ be a finite field with $q=p^m$, where $p$ is an odd prime and $m\in \mathbb{N}$. Let $\chi$ be the quadratic character of $\mathbb{F}_q$ and let $\psi_1$ be the canonical additive character of $\mathbb{F}_q$. Then
		$$G(\chi,\psi_1) =\begin{cases}
			(-1)^{m-1}q^{\frac{1}{2}}, & \text{if } p\equiv1\pmod 4,\\
			(-1)^{m-1}i^{m}q^{\frac{1}{2}}, & \text{if } p\equiv3\pmod 4.
		\end{cases}$$
		Furthermore, we have
		$$G^2(\chi,\psi_1)=q\cdot\chi(-1).$$
		\label{lemma G2}
	\end{lemma}
	The next lemma shows that, for any $\mathbb{F}_p$-subspace $V$ of $\mathbb{F}_q$, the 
	polynomial $P_V(x)=\prod_{v \in V}(x-v)$ is a $p$-linearized polynomial.
	\begin{lemma}\cite{Lidl-Nie-1996}\label{lemma p-poly}
		Let $V$ be an $r$-dimensional $\mathbb{F}_p$-subspace of $\mathbb{F}_q$, and define 
		$$
		P_V(x)=\prod_{v \in V}(x-v),
		$$
		then $P_V(x)$ is a $p$-linearized polynomial of degree $p^r$ in $\mathbb{F}_q[x]$ and its formal derivative is a nonzero constant $$c=P_V^{\prime}(x)=\prod\limits_{v \in V \backslash\{0\}}(-v) \in \mathbb{F}_q^*.$$
	\end{lemma}
\subsection{The Li-Wan distinct coordinate sieve}
	In this subsection, we recall some results about Li-Wan distinct coordinate sieve and signless Stirling numbers of the first kind. Let $\Omega$ be a finite set and $n\geq 1$ be an integer. The Cartesian product of $n$ copies of $\Omega$ is defined as $\Omega^{n}=\Omega\times\Omega\times\cdots\times\Omega$. For any $X\subseteq \Omega^{n}$,  define 
	$$\overline{X}=\{(x_1,x_2,\dots,x_{n})\in X:x_i\neq x_j, ~\forall ~i\neq j\}.$$
	Therefore, $\overline{X}$ is the subset of $X$ with pairwise distinct coordinates.
	Let $S_{n}$ be the  symmetric group on $n$ elements and $G$ be a subgroup of $S_{n}$. We call a  subset $X\subseteq \Omega^{n}$ $G$-symmetric if for any $\mathbf{x}=(x_1,x_2,\dots,x_{n})\in X$ and $g\in G$, we have 
	$$(x_{g(1)},x_{g(2)},\dots,x_{g(n)})\in X.$$  In particular, we call  $X$  symmetric if this condition holds for any $g\in S_{n}$.
	For  $\tau\in S_{n}$, write its disjoint cycle product as $$\tau=(i_1i_2\cdots i_{a_1})(j_1j_2\cdots j_{a_2})\cdots(l_1l_2\cdots l_{a_s}),$$
	where $a_i\geq 1$ for $1\leq i\leq s$ and $\sum\limits_{i=1}^sa_i=n$. 	Let $\ell(\tau)$ denote the number of disjoint cycles of $\tau$, and the sign of $\tau$ is given by $\mathrm{sign}(\tau)=(-1)^{n-\ell(\tau)}$. 
	For each $\tau=(i_1i_2\cdots i_{a_1})(j_1j_2\cdots j_{a_2})\cdots(l_1l_2\cdots l_{a_s})\in S_{n}$, define
	$$X_{\tau}=\{(x_1,x_2,\dots,x_{n})\in X:x_{i_1}=\cdots=x_{i_{a_1}},\dots,x_{l_1}=\cdots=x_{l_{a_s}}\}.$$
	If $X$ is symmetric and $\tau_1, \tau_2\in S_{n}$ are conjugate, then we have $|X_{\tau_1}|=|X_{\tau_2}|$ .
	For $1\leq j\leq n$, let $m_j(\tau)$ denote the number of cycles of length $j$ in $\tau$, i.e., 
	$m_j(\tau)=|\{i\in\{1,2,\dots,s\}:a_i=j\}|$. Then the number $C(\tau)$ of permutations conjugate to $\tau$ is \cite{SRP-1997} :
	\begin{equation}
		C(\tau)=\frac{(n)!}{\prod\limits_{i=1}^sa_i\prod\limits_{j=1}^{n}(m_j(\tau)!)}.
		\label{eq Ctau}
	\end{equation}
	With the above preparations, we now introduce the Li–Wan distinct coordinate sieve.
	\begin{lemma}\cite{LJY-WDQ-2010}
		For any $\tau\in S_{n}$, let $[\tau]$ denote the conjugacy class containing $\tau$ and let
		 $C_{n}$ be the set of conjugacy classes of $S_{n}$. If $X$ is symmetric, then
		$$|\overline{X}|=\sum\limits_{[\tau]\in C_{n}}\mathrm{sign}(\tau)C(\tau)|X_{\tau}|.$$
		\label{lemma WanDQ}
	\end{lemma}
	To simplify the summation arising from this sieve, we recall an identity for signless Stirling numbers of the first kind. For $0\leq i\leq n$, let $c(n,i)$ be the signless Stirling number of the first kind, namely, the number of permutations in $S_{n}$ with exactly $i$ cycles. These numbers satisfy the following identity.
	\begin{lemma}\cite{SRP-1997}
		Let $c(n,i)$ be the signless Stirling number of the first kind, then
		$$\sum\limits_{i=0}^{n}(-1)^{n-i}c(n,i)q^i=(q)_{n},$$
		where $(q)_{n}=q(q-1)\cdots (q-k+2)$ for $k\in\mathbb{Z}^{+}$ and $(q)_0=1$.
		\label{lemma SNumber}
	\end{lemma}
	\section{Dual Codes And Self-orthogonality Of TGRL Codes}
	In this section, we present the parity-check matrix of TGRL codes and show that TGRL codes and their dual codes are MDS, AMDS, or AAMDS when $l=k-2$ and $l=k-1$. 
	Furthermore, we prove that for $1\leq l\leq k$, TGRL codes are Euclidean self-orthogonal only if $l=k-2$. In this case, we establish a necessary and sufficient condition for TGRL codes to be Euclidean self-orthogonal and construct several families of Euclidean self-orthogonal codes with lengths up to $q+2$. 

	Recall that $A=\{\alpha_1,\alpha_2,\dots,\alpha_n\}\subseteq\mathbb{F}_q$ with distinct elements $\alpha_1,\dots,\alpha_n$ and $\boldsymbol{v}=(v_1,\dots,v_n)\in(\mathbb{F}_q^{*})^n$. For convenience, we write $\sigma_i$ in place of 
    $\sigma_i(A)$ throughout this paper. 
	Suppose $k$ and $l$ are integers satisfying $3\leq k< n$ and $0\leq l\leq k-1$, and let $\delta,\eta\in\mathbb{F}_q$. We consider the twisted GRL code $\mathrm{TGRL}_{k,l}(A,\boldsymbol{v},\delta,\eta)$, whose generator matrix $G$ is given as follows:
	\begin{equation}
		G=\left(
		\begin{array}{ccccc}
			v_1&\cdots& v_n&0&0\\
			v_1\alpha_1 &\cdots&v_n\alpha_n&0&0\\
			\vdots&\ddots&\vdots&\vdots&\vdots\\
			v_1(\alpha_1^{l}+\eta\alpha_1^{k}) & \cdots&v_n(\alpha_n^{l}+\eta\alpha_n^{k})&0&0\\
			\vdots&\ddots&\vdots&\vdots&\vdots\\
			v_1\alpha_1^{k-2}&\cdots&v_n\alpha_n^{k-2}&0&1\\
			v_1\alpha_1^{k-1}&\cdots&v_n\alpha_n^{k-1}&1&\delta 
		\end{array}\right).   
		\label{eq:G}
	\end{equation}
	\subsection{The parity-check matrix of TGRL codes}
	The following  two lemmas are necessary to determine the parity-check matrix of the TGRL code.
\begin{lemma}\label{Lemma ditui a_{n-1}^t}
Let $A=\{\alpha_1,\dots,\alpha_n\}\subseteq\mathbb{F}_q$ with distinct elements $\alpha_1,\dots,\alpha_n$, and let $\sigma_i=\sigma_i(A)$. For any $1\leq i\leq n$, define $u_i=\prod\limits_{j=1,j\neq i}^n(\alpha_i-\alpha_j)^{-1}$. For $0\leq t\leq n-1$, let $a_{n-1}^{(t)}=\sum\limits_{i=1}^n u_i \alpha_i^{n-1+t}$. Then we have $a_{n-1}^{(0)}=1$ and 
$$a_{n-1}^{(t)}=\sum\limits_{i=1}^t(-1)^{i-1}\sigma_ia_{n-1}^{(t-i)},~1\leq t\leq n-1.$$
\end{lemma}
	\begin{proof}
		By Lemma \ref{Lemma sum}, we have $a_{n-1}^{(0)}=1$.
		Let $\prod\limits_{i=1}^n(x-\alpha_i)=\sum\limits_{i=0}^nc_ix^{n-i}$, where $c_0=1$ and $c_i=(-1)^i\sigma_i$ for $1\leq i\leq n$.
		 Let $b_0,b_1,\dots,b_{t-1}$ satisfy \eqref{eq: b_i}, i.e., $b_0=1$ and $b_r=-\sum\limits_{i=1}^rc_ib_{r-i}$ for $1\leq r\leq t-1$.
		Again by Lemma \ref{Lemma sum}, we obtain
		$$a_{n-1}^{(r)}=-(c_rb_0+c_{r-1}b_1+\cdots+c_1b_{r-1})=b_r,~ 1\leq r\leq t-1.$$
		When $1\leq i\leq t$, we have $0\leq t-i\leq t-1$,
		it  follows from Lemma \ref{Lemma sum} that
		$$a_{n-1}^{(t)}=-\sum\limits_{i=1}^tc_ib_{t-i}=\sum\limits_{i=1}^t(-1)^{i-1}\sigma_i a_{n-1}^{(t-i)},$$
		which completes the proof.
	\end{proof}
\begin{lemma}\label{lemma: F sum}
Suppose $k$ and $l$ are integers satisfying $3\leq k<n$ and $0\leq l\leq k-1$. 	Let $A=\{\alpha_1,\dots,\alpha_n\}\subseteq\mathbb{F}_q$ with distinct elements $\alpha_1,\dots,\alpha_n$, and let $\sigma_i=\sigma_i(A)$. For $1\leq i\leq n$, define $u_i=\prod\limits_{j=1,j\neq i}^n(\alpha_i-\alpha_j)^{-1}$.
 For $\eta\in\mathbb{F}_q$, define $F(x)= x^{n-k-1}-\eta (\sum\limits_{i=0}^{k-l}(-1)^{i}\sigma_ix^{n-l-1-i})$. Then, for any $0\leq r\leq k$, we have
$$\sum\limits_{i=1}^nu_i\alpha_i^rF(\alpha_i)=
\begin{cases}
-\eta, &r=l,\\
1, & r=k,\\
0, & r\in\{0,1,2,\dots,k\}\backslash\{l,k\}.
\end{cases}$$
\end{lemma}
\begin{proof}
For $0\leq r\leq k$, we have $n-k-1+r\leq n-1$, with equality if and only if $r=k$. Hence, by Lemma \ref{Lemma sum}, 
$$\sum\limits_{i=1}^nu_i\alpha_i^{n-k-1+r}=
\begin{cases}
1, & r=k\\
0, & 0\leq r<k.
\end{cases}$$
Similarly, for $0\leq r\leq l$, Lemma \ref{Lemma sum} gives
$$\sum\limits_{j=0}^{k-l}(-1)^j\sigma_j\sum\limits_{i=1}^nu_i\alpha_i^{n-l-1+r-j}
=\begin{cases}
1, &r=l,\\
0, &0\leq r<l.
\end{cases}$$
Next, consider the case $l<r\leq k$. Since $r-l-1\geq 0$, we have 
$$\sum\limits_{j=0}^{n}(-1)^j\sigma_j\sum\limits_{i=1}^nu_i\alpha_i^{n-l-1+r-j}=\sum\limits_{i=1}^nu_i\sum\limits_{j=0}^n(-1)^j\sigma_j\alpha_i^{n-l-1+r-j}=\sum\limits_{i=1}^nu_i\alpha_i^{r-l-1}\prod\limits_{j=1}^n(\alpha_i-\alpha_j)=0.$$  
Therefore,
\begin{equation*}
\sum\limits_{j=0}^{k-l}(-1)^j\sigma_j\sum\limits_{i=1}^nu_i\alpha_i^{n-l-1+r-j}=-\sum\limits_{j=k-l+1}^{n}(-1)^j\sigma_j\sum\limits_{i=1}^nu_i\alpha_i^{n-l-1+r-j}=0,
\label{eq: 0}
\end{equation*}
where the last equality follows from Lemma  \ref{Lemma sum}, since every exponent involved is at most $n-2$.
By the definition of $F(x)$, we obtain
\begin{align*}
\sum\limits_{i=1}^nu_i\alpha_i^rF(\alpha_i)&=\sum\limits_{i=1}^nu_i\alpha_i^{n-k-1+r}-\eta\sum\limits_{j=0}^{k-l}(-1)^j\sigma_j\sum\limits_{i=1}^nu_i\alpha_i^{n-l-1+r-j}\\
&=\begin{cases}
-\eta, &r=l,\\
1, & r=k,\\
0, & r\in\{0,1,2,\dots,k\}\backslash\{l,k\},
\end{cases}
\end{align*}
which completes the proof.
\end{proof}
Combining Lemmas \ref{Lemma ditui a_{n-1}^t} and \ref{lemma: F sum}, we present a parity check matrix of $\mathrm{TGRL}_{k,l}(A,\boldsymbol{v},\delta)$ in the following theorem.
\begin{theorem}
Suppose $k$ and $l$ are integers satisfying $3\leq k<n$ and $0\leq l\leq k-1$. Let $A=\{\alpha_1,\alpha_2,\dots,\alpha_n\}\subseteq\mathbb{F}_q$ with distinct elements $\alpha_1,\dots,\alpha_n$, and let $\sigma_i=\sigma_i(A)$. Let $\boldsymbol{v}=(v_1,\dots,v_n)\in(\mathbb{F}_q^{*})^n$ and $\delta,\eta\in\mathbb{F}_q$, and define $u_i=\prod\limits_{j=1,j\neq i}^n(\alpha_i-\alpha_j)^{-1}$ and $w_i=\frac{u_i}{v_i}$ for $1\leq i\leq n$.
\begin{enumerate}
	\item When $l=k-2$,
	$$H=\left(
	\begin{array}{ccccc}
	w_1 & \cdots&w_n&0&0 \\
	w_1\alpha_1 &\cdots& w_n\alpha_n&0&0\\
	\vdots&&\vdots&\vdots&\vdots\\
	w_1\alpha_1^{n-k-2}&\cdots&w_n\alpha_n^{n-k-2}&0&0\\
	w_1\alpha_1^{n-k-1}&\cdots&w_n\alpha_n^{n-k-1}&\delta\eta&-\eta\\
	w_1\alpha_1^{n-k}&\cdots&w_n\alpha_n^{n-k}&\delta\eta \sigma_1-1&-\eta \sigma_1\\
	w_1\alpha_1^{n-k+1}&\cdots&w_n\alpha_n^{n-k+1}&\delta\eta (\sigma_1^2-\sigma_2)+\delta-\sigma_1&-\eta (\sigma_1^2-\sigma_2)-1
	\end{array}
	\right)$$
    is a parity-check matrix of $\mathrm{TGRL}_{k,l}(A,\boldsymbol{v},\delta,\eta)$.
   \item When $l=k-1$,
	$$H=
	\begin{pmatrix}
	w_1 & \cdots&w_n &0&0\\
	w_1\alpha_1&\cdots&w_1\alpha_n&0&0\\
	\vdots&\ddots&\vdots&\vdots&\vdots\\w_1\alpha_1^{n-k-2}&\cdots&w_n\alpha_n^{n-k-2}&0&0\\
	w_1\alpha_1^{n-k-1}&\cdots&w_n\alpha_n^{n-k-1}&-\eta &0\\
	w_1\alpha_1^{n-k}&\cdots&w_n\alpha_n^{n-k}&\eta \sigma_1-1&0\\
	w_1\alpha_1^{n-k+1}&\cdots&w_n\alpha_n^{n-k+1}&-\eta (\sigma_1^2-\sigma_2)-\sigma_1+\delta&-1    
	\end{pmatrix}
	$$
	is a parity-check matrix of $\mathrm{TGRL}_{k,l}(A,\boldsymbol{v},\delta,\eta)$.
	\item When $0\leq l\leq k-3$, let $F(x)= x^{n-k-1}-\eta (\sum\limits_{i=0}^{k-l}(-1)^{i}\sigma_ix^{n-l-1-i})$. Then 
	$$H=
	\begin{pmatrix}
	w_1 & \cdots&w_n&0&0 \\
	w_1\alpha_1 &\cdots& w_n\alpha_n&0&0\\
	\vdots&&\vdots&\vdots&\vdots\\
	w_1\alpha_1^{n-k-2}&\cdots&w_n\alpha_n^{n-k-2}&0&0\\
	w_1F(\alpha_1)&\cdots&w_nF(\alpha_n)&0&0\\
	w_1(\alpha_1^{n-k}-\sigma_1\alpha_1^{n-k-1})&\cdots&w_n(\alpha_n^{n-k}-\sigma_1\alpha_n^{n-k-1})&-1&0\\
	w_1(\alpha_1^{n-k+1}-(\sigma_1^2-\sigma_2)\alpha_1^{n-k-1})&\cdots&w_n(\alpha_n^{n-k+1}-(\sigma_1^2-\sigma_2)\alpha_n^{n-k-1})&\delta-\sigma_1&-1
	\end{pmatrix}
	$$
	is a parity-check matrix of $\mathrm{TGRL}_{k,l}(A,\boldsymbol{v},\delta,\eta)$.
	\end{enumerate}
	\label{th parity check matrix}
\end{theorem}
\begin{proof}
We only prove the case {$0\leq l\leq k-3$}, while the cases $l=k-2$ and $l=k-1$ can be obtained similarly. Let 
$$G=\begin{pmatrix}
\mathbf{g}_0\\\vdots\\\mathbf{g}_{k-1}
\end{pmatrix}~\text{and}~
H=
\begin{pmatrix}
\mathbf{h}_0\\\vdots\\\mathbf{h}_{n-k+1}  
\end{pmatrix}.$$
Note that the rank of $H$ is $n+2-k$, so it suffices to prove that 
$$\langle\mathbf{g}_r,\mathbf{h}_s\rangle=0, ~\forall ~0\leq r\leq k-1, 0\leq s\leq n-k+1.$$
\textbf{Case 1}. For any $0\leq r\leq k-1$ and $0\leq s\leq n-k-2$, it follows easily from Lemma \ref{Lemma sum} that $\langle\mathbf{g}_r,\mathbf{h}_s\rangle=0$. \\
\textbf{Case 2}. Fix $s=n-k-1$. For $0\leq r\leq k-1$ with $r\neq l$,  Lemma \ref{lemma: F sum} gives
$$\langle\mathbf{g}_r,\mathbf{h}_s\rangle=\sum\limits_{i=1}^nu_i\alpha_i^rF(\alpha_i)=0.$$
For $r=l$,  we similarly obtain
$$\langle\mathbf{g}_r,\mathbf{h}_s\rangle=\sum\limits_{i=1}^nu_i\alpha_i^lF(\alpha_i)+\eta\sum\limits_{i=1}^nu_i\alpha_i^kF(\alpha_i)=-\eta+\eta=0.$$
\textbf{Case 3}. Fix $s=n-k$. For $0\leq r\leq k-2$ with $r\neq l$,  Lemmas \ref{Lemma sum} immediately yields $\langle\mathbf{g}_r,\mathbf{h}_s\rangle=0$. For $r=k-1$ and $r\neq l$, it follows from Lemmas  \ref{Lemma sum} and \ref{Lemma ditui a_{n-1}^t} that $$\langle\mathbf{g}_r,\mathbf{h}_s\rangle=\sum\limits_{i=1}^nu_i\alpha_i^{n-1}-\sigma_1\sum\limits_{i=1}^nu_i\alpha_i^{n-2}-1=a_{n-1}^{(0)}-1=0.$$
For $r=l$, we similarly obtain
\begin{align*}
\langle\mathbf{g}_r,\mathbf{h}_s\rangle&= \sum\limits_{i=1}^nu_i\alpha_i^{l+n-k}-\sigma_1\sum\limits_{i=1}^nu_i\alpha_i^{l+n-k-1}+\eta\sum\limits_{i=1}^nu_i\alpha_i^{n}-\eta\sigma_1\sum\limits_{i=1}^nu_i\alpha_i^{n-1} \\
&=\eta a_{n-1}^{(1)}-\eta\sigma_1=0.
\end{align*}
\textbf{Case 4}. Fix $s=n-k+1$. For $0\leq r\leq k-1$ with $r\neq l$, it follows from Lemmas \ref{Lemma sum} and \ref{Lemma ditui a_{n-1}^t} that
$$\langle\mathbf{g}_r,\mathbf{h}_s\rangle=\sum\limits_{i=1}^nu_i\alpha_i^{r+n-k+1}-(\sigma_1^2-\sigma_2)\sum\limits_{i=1}^nu_i\alpha_i^{r+n-k-1}=0.$$
For $r=l$, we similarly obtain
\begin{align*}
\langle\mathbf{g}_r,\mathbf{h}_s\rangle&=\sum\limits_{i=1}^nu_i\alpha_i^{l+n-k+1}-(\sigma_1^2-\sigma_2)\sum\limits_{i=1}^nu_i\alpha_i^{l+n-k-1}+\eta\sum\limits_{i=1}^nu_i\alpha_i^{n+1}-\eta(\sigma_1^2-\sigma_2)\sum\limits_{i=1}^nu_i\alpha_i^{n-1}\\
&=\eta a_{n-1}^{(2)}-\eta(\sigma_1^2-\sigma_2)=0.
\end{align*}
Combining Cases 1--4, we complete the proof.
\end{proof}
\begin{remark}
Lei et al.~\cite[Lemma~2.3]{LeiHY-GuHJ-ZhangJ} also derived parity-check matrices for TGRL codes in the two
special cases $\ell=k-2$ and $\ell=k-1$ with $\eta\ne 0$. 	By contrast, Theorem \ref{th parity check matrix} extends this result to the range $0\leq l\leq k-3$.
\end{remark}
For $l=k-1$ and $l=k-2$,  we can obtain that the Singleton defects of TGRL codes and their dual codes are at most $2$.
\begin{corollary}
Suppose $k$ and $l$ are integers satisfying $3\leq k< n$ and $1\leq l\leq k-1$. Let $A=\{\alpha_1,\alpha_2,\dots,\alpha_n\}\subseteq\mathbb{F}_q$ with distinct elements $\alpha_1,\dots,\alpha_n$, $\boldsymbol{v}=(v_1,\dots,v_n)\in(\mathbb{F}_q^{*})^n$ and let $\delta,\eta\in\mathbb{F}_q$.
For $l=k-1$ and $l=k-2$,  both $\mathrm{TGRL}_{k,l}(A,\boldsymbol{v},\delta,\eta)$ and $\mathrm{TGRL}_{k,l}(A,\boldsymbol{v},\delta,\eta)^{\perp}$ are MDS,  AMDS, or AAMDS. 
	\end{corollary}
	\begin{proof}
		By the Singleton bound,  $$d(\mathrm{TGRL}_{k,l}(A,\boldsymbol{v},\delta,\eta))\leq n-k+3~\text{and}~ d(\mathrm{TGRL}_{k,l}(A,\boldsymbol{v},\delta,\eta)^{\perp})\leq k+1.$$ 
		If $\mathbf{c}=(c_1,\dots,c_n,c_{n+1},c_{n+2})\in \mathrm{TGRL}_{k,l}(A,\boldsymbol{v},\delta,\eta)^{\perp}$, then there exists a polynomial $g(x)\in\mathbb{F}_q[x]$ with $\deg(g)\leq n-k+1$ such that
		$c_j=w_jg(\alpha_j)$ for $1\leq j\leq n$.
		Thus,  $$\mathrm{wt}(\mathbf{c})\geq|\{1\leq j\leq n: c_j\neq 0\}|\geq k-1.$$
		By Lemma \ref{lemma quehang}, it is easy to show that any $n-k$ columns of $H$ are linearly independent, and hence $d(\mathrm{TGRL}_{k,l}(A,\boldsymbol{v},\delta,\eta))\geq n-k+1$. 
		From the above discussion, we have $S(\mathrm{TGRL}_{k,l}(A,\boldsymbol{v},\delta,\eta))\leq 2$ and $S(\mathrm{TGRL}_{k,l}(A,\boldsymbol{v},\delta,\eta)^{\perp})\leq 2$, which completes the proof.
	\end{proof}
	\subsection{The self-orthogonality of TGRL codes}
	When $0\leq l\leq k-3$ or $l=k-1$, the following theorem shows that the code $\mathrm{TGRL}_{k,l}(A,\boldsymbol{v},\delta,\eta)$ is not Euclidean self-orthogonal.
	\begin{theorem}
		Suppose $k$ and $l$ are integers satisfying $3\leq k< n$ and $0\leq l\leq k-1$. Let $A=\{\alpha_1,\alpha_2,\dots,\alpha_n\}\subseteq\mathbb{F}_q$ with distinct elements $\alpha_1,\dots,\alpha_n$, $\boldsymbol{v}=(v_1,\dots,v_n)\in(\mathbb{F}_q^{*})^n$ and let $\delta,\eta\in\mathbb{F}_q$. Then we have the following results.
		\begin{enumerate}
			\item For $k\geq 4$, $\mathrm{TGRL}_{k,k-1}(A,\boldsymbol{v},\delta,\eta)$  is not Euclidean self-orthogonal.
			\item For $0\leq l\leq k-3$ and $k\geq 5$,  $\mathrm{TGRL}_{k,l}(A,\boldsymbol{v},\delta,\eta)$  is not Euclidean self-orthogonal.
		\end{enumerate}
		\label{th not so}
	\end{theorem}
	\begin{proof}
		We prove only the case $0\leq l\leq k-3$, and the remaining case $l=k-1$ can be obtained similarly. Assume that $\mathrm{TGRL}_{k,l}(A,\boldsymbol{v},\delta,\eta)$  is Euclidean self-orthogonal and denote by $\mathbf{g}_i$ the $(i+1)$-th row of $G$, where $0\leq i\leq k-1$.
			Since $\mathrm{TGRL}_{k,l}(A,\boldsymbol{v},\delta,\eta)$  is Euclidean self-orthogonal if and only if $GG^{T}=0$, we have
			$\langle\mathbf{g}_{k-2},\mathbf{g}_{k-2}\rangle=\sum\limits_{i=1}^n v_i^2\alpha_i^{2k-4}+1=0$, implying $$\sum\limits_{i=1}^n v_i^2\alpha_i^{2k-4}=-1.$$ 
			If $0\leq l\leq k-4$, then $\langle\mathbf{g}_{k-3},\mathbf{g}_{k-1}\rangle=\sum\limits_{i=1}^nv_i^2\alpha_i^{2k-4}=-1\neq 0,$ which contradicts $GG^{T}=0$. If $l=k-3$ and $k\geq 5$, then we have $\langle\mathbf{g}_{k-5},\mathbf{g}_{k-2}\rangle=\sum\limits_{i=1}^nv_i^2\alpha_i^{2k-7}=0$ and $\langle\mathbf{g}_{k-4},\mathbf{g}_{k-3}\rangle=\sum\limits_{i=1}^nv_i^2\alpha_i^{k-4}(\alpha_i^{k-3}+\eta\alpha_i^k)=-\eta=0$, which implies that $\eta=0$.
			Consequently, $\langle\mathbf{g}_{k-3},\mathbf{g}_{k-1}\rangle=\sum\limits_{i=1}^nv_i^2\alpha_i^{2k-4}=-1\neq 0$, which contradicts $GG^{T}=0$.
			By the above discussions, we complete the proof.
		\end{proof}
		Similarly, the following theorem shows that the code $\mathrm{TGRL}_{k,l}(A,\boldsymbol{v},\delta,\eta)$ is not Euclidean self-dual for $l=k-2$.
		\begin{theorem}
		Suppose $k$ is an integer satisfying $4\leq k< n$. Let $A=\{\alpha_1,\alpha_2,\dots,\alpha_n\}\subseteq\mathbb{F}_q$ with distinct elements $\alpha_1,\dots,\alpha_n$, $\boldsymbol{v}=(v_1,\dots,v_n)\in(\mathbb{F}_q^{*})^n$ and let $\delta,\eta\in\mathbb{F}_q$. Then we have
		$\mathrm{TGRL}_{k,k-2}(A,\boldsymbol{v},\delta,\eta)$ is not Euclidean self-dual.
		\end{theorem}
		\begin{proof}
		Assume that $\mathrm{TGRL}_{k,k-2}(A,\boldsymbol{v},\delta,\eta)$ is Euclidean self-dual, then we obtain $n+2=2k$ and $GG^{T}=0$.  If $\eta=0$, then we have
		$\langle\mathbf{g}_{k-3},\mathbf{g}_{k-1}\rangle=\sum\limits_{i=1}^nv_i^2\alpha_i^{2k+4}=0$ and 
		$\langle\mathbf{g}_{k-2},\mathbf{g}_{k-2}\rangle=\sum\limits_{i=1}^nv_i^2\alpha_i^{2k+4}+1=0$, which  yields a contradiction. For $\eta\neq 0$, let $S_t=\sum\limits_{i=1}^nv_i\alpha_i^t$, it follows from $GG^{T}=0$ that $S_0=S_1=\dots=S_{n-1}=0$, i.e.,
		$$\begin{pmatrix}
			1&1&\dots&1\\
			\alpha_1&\alpha_2&\dots&\alpha_n\\
			\vdots&\vdots&&\vdots\\
			\alpha_1^{n-1}&\alpha_2^{n-1}&\cdots&\alpha_n^{n-1}
		 \end{pmatrix}
		 \begin{pmatrix}
		 	1\\1\\\vdots\\1
		 \end{pmatrix}
		 =0.$$
		This contradicts that $\alpha_1,\alpha_2,\dots,\alpha_n$ are distinct elements in $\mathbb{F}_q$. 
		\end{proof}
		Furthermore, we provide  a necessary and suﬃcient condition for the  code  $\mathrm{TGRL}_{k,k-2}(A,\boldsymbol{v},\delta,\eta)$ to be Euclidean self-orthogonal.
\begin{theorem}\label{th so}
Suppose $k$ is an integer satisfying $4\leq k\leq \frac{n-1}{2}$. Let $A=\{\alpha_1,\alpha_2,\dots,\alpha_n\}\subseteq\mathbb{F}_q$ with distinct elements $\alpha_1,\dots,\alpha_n$, $\boldsymbol{v}=(v_1,\dots,v_n)\in(\mathbb{F}_q^{*})^n$, and let $\delta,\eta\in\mathbb{F}_q$.
For $1\leq i\leq n$, define $u_i=\prod\limits_{j=1,j\neq i}^n(\alpha_i-\alpha_j)^{-1}$.
Then $\mathrm{TGRL}_{k,k-2}(A,\boldsymbol{v},\delta,\eta)$ is Euclidean self-orthogonal if and only if $\eta\neq 0$ and there exists some nonzero polynomial $g(x)=\sum\limits_{i=0}^{n-2k+1}g_ix^i\in\mathbb{F}_q[x]$ satisfying the following two conditions.
\begin{enumerate}
\item $v_i^2=u_ig(\alpha_i)$ for $1\leq i\leq n$,
\item $g_{n-2k+1}=-(1+\delta^2)$, $g_{n-2k}=(1+\delta^2)\sigma_1-\frac{\delta}{\eta}$ and $g_{n-2k-1}=(1+\delta^2)(\frac{2}{\eta}-\sigma_2)+\frac{\delta\sigma_1}{\eta}-\frac{1}{\eta^2}$.
\end{enumerate}	
\label{th k-2 so}
\end{theorem}
\begin{proof}
			Let
			$$\mathcal{P}_{k,\eta}=\{f(x)=\sum\limits_{i=0}^{k-3}f_ix^i+f_{k-2}(x^{k-2}+\eta x^k)+f_{k-1}x^{k-1}:  f_i \in\mathbb{F}_q\}.$$
			Then for any $\mathbf{c}\in \mathrm{TGRL}_{k,k-2}(A,\boldsymbol{v},\delta,\eta)$, there exists some polynomial $f(x)\in \mathcal{P}_{k,\eta}$ such that
			\begin{equation}
				\mathbf{c}=(v_1f(\alpha_1),\dots,v_nf(\alpha_n),f_{k-1},f_{k-2}+f_{k-1}\delta ).
				\label{eq: c}
			\end{equation}
			On the other hand, let $m=n-k+1$.
			For any $\mathbf{c}^{\perp}\in \mathrm{TGRL}_{k,k-2}(A,\boldsymbol{v},\delta,\eta)^{\perp}$, by Theorem \ref{th parity check matrix}, there exists some polynomial $h(x)=\sum\limits_{i=0}^{m}h_ix^i\in\mathbb{F}_q[x]$ such that
			\begin{equation}
				\mathbf{c}^{\perp}=(w_1h(\alpha_1),\dots,w_nh(\alpha_n),\delta\eta L(h)-h_{m-1}+(\delta-\sigma_1)h_m,-\eta L(h)-h_m),
				\label{eq: c dual}
			\end{equation}
			where $L(h)=h_{m-2}+\sigma_1h_{m-1}+(\delta-\sigma_1)h_m$.
			
\textbf{Necessity:} Assume that $\mathrm{TGRL}_{k,k-2}(A,\boldsymbol{v},\delta,\eta)\subseteq \mathrm{TGRL}_{k,k-2}(A,\boldsymbol{v},\delta,\eta)^{\perp}$, and we first prove that $\eta\neq 0$. If $\eta=0$, then we have
$\langle\mathbf{g}_{k-3},\mathbf{g}_{k-1}\rangle=\sum\limits_{i=1}^nv_i^2\alpha_i^{2k-4}=0$ and 
$\langle\mathbf{g}_{k-2},\mathbf{g}_{k-2}\rangle=\sum\limits_{i=1}^nv_i^2\alpha_i^{2k-4}+1=0$, which  yields a contradiction.
			
For any $\mathbf{c}=(v_1f(\alpha_1),\dots,v_nf(\alpha_n),f_{k-1},f_{k-2}+f_{k-1}\delta)\in \mathrm{TGRL}_{k,k-2}(A,\boldsymbol{v},\delta,\eta)\subseteq \mathrm{TGRL}_{k,k-2}(A,\boldsymbol{v},\delta,\eta)^{\perp}$, 
there exists a polynomial $h(x)=\sum\limits_{i=0}^{m}h_ix^i\in\mathbb{F}_q[x]$ such that
\begin{equation}
(v_1f(\alpha_1),\dots,v_nf(\alpha_n),f_{k-1},f_{k-2}+f_{k-1}\delta )=(w_1h(\alpha_1),\dots,w_nh(\alpha_n),\delta\eta L(h)-h_{m-1}+(\delta-\sigma_1)h_m,-\eta L(h)-h_m). \label{eq f h biaoshi}
\end{equation}
In particular, choosing $f(x)=1$, then there exists a nonzero polynomial $g(x)=\sum\limits_{i=0}^{m}g_ix^i\in\mathbb{F}_q[x]$ such that $$g(\alpha_i)=\frac{v_i^2}{u_i},~\text{for}~1\leq i\leq n$$
and 
\begin{equation}
g_{m-1}+\sigma_1g_m=-f_{k-2}\delta-(1+\delta^2)f_{k-1},~ g_m+\eta(g_{m-2}+\sigma_1g_{m-1}+(\sigma_1^2-\sigma_2)g_m)=-f_{k-2}-f_{k-1}\delta. \label{eq: 2} 
\end{equation}
			
Next, we show that $\deg(g(x))\leq n-2k+1$. Since $k\geq 4$, we can consider the case $f(x)=x$. Similarly, there exists a nonzero polynomial $h_1(x)\in\mathbb{F}_q[x]$ with $\deg(h_1(x))\leq m$ such that
$$h_1(\alpha_i)=\alpha_i\frac{v_i^2}{u_i}=\alpha_ig(\alpha_i)~\text{for}~1\leq i\leq n.$$
Since $\deg(h_1(x)-xg(x))\leq m+1=n-k+2<n$, we have $h_1(x)=xg(x)$, which implies that the coefficient $g_{m}$ of $x^m$ in $g(x)$ is zero. By Eq.\eqref{eq: 2}, we can obtain that $g_{m-1}=0$ and $g_{m-2}=0$, implying $\deg(g(x))\leq m-3$. Similarly, by the same argument for $f(x)=x^{k-1}$ and $f(x)=x^{k-3}$, we obtain $\deg(g(x))\leq n-2k+1$. 
\par
			Let $m^{\prime}=n-2k+1$, we now determine $g_{m^{\prime}}$, $g_{m^{\prime}-1}$ and $g_{m^{\prime}-2}$ in the following.
			For any $f(x)\in \mathcal{P}_{k,\eta}$, as in the case $f(x)=x$, there exists a polynomial $h(x)=\sum\limits_{i=0}^mh_ix^i\in\mathbb{F}_q[x]$ such that $h(x)=g(x)f(x)$. 
			Comparing the coefficients of $x^m$, $x^{m-1}$ and $x^{m-2}$ in the two forms of $h(x)$, we have
			$$h_m=\eta f_{k-2} g_{m^{\prime}}, h_{m-1}=\eta f_{k-2}g_{m^{\prime}-1}+f_{k-1} g_{m^{\prime}}~\text{and}~h_{m-2}=f_{k-2}g_{m^{\prime}}+\eta f_{k-2} g_{m^{\prime}-2}+f_{k-1} g_{m^{\prime}-1}.$$ Combined with \eqref{eq f h biaoshi}, for any $f(x)\in \mathcal{P}_{k,\eta}$, we have 
			$$(\eta(g_{m^{\prime}-1}+\sigma_1g_{m^{\prime}})+\delta)f_{k-2}+(g_{m^{\prime}}+1+\delta^2)f_{k-1}=0$$
			and 
			$$(2\eta g_{m^{\prime}}+\eta^2(g_{m^{\prime}}+\sigma_1g_{m^{\prime}-1}+(\sigma_1^2-\sigma_2)g_{m^{\prime}})) f_{k-2}+\eta(g_{m^{\prime}-1}+\sigma_1g_{m^{\prime}})f_{k-1}=-f_{k-2}-\delta f_{k-1}.$$
			Since $f\in\mathcal{P}_{k,\eta}$ is arbitrary, taking $(f_{k-1},f_{k-2})=(1,0)$ and $(f_{k-1},f_{k-2})=(0,1)$, we  obtain
				$$g_{n-2k+1}=-(1+\delta^2),~ g_{n-2k}=(1+\delta^2)\sigma_1-\frac{\delta}{\eta},~ g_{n-2k-1}=(1+\delta^2)(\frac{2}{\eta}-\sigma_2)+\frac{\delta\sigma_1}{\eta}-\frac{1}{\eta^2}.$$
				
\textbf{Sufficiency}: Assume that $\eta\neq 0$ and there exists a nonzero polynomial $g(x)=\sum\limits_{i=0}^{n-2k+1}g_ix^i\in\mathbb{F}_q[x]$ satisfying the two conditions given in the theorem. Next, we will show that $\mathrm{TGRL}_{k,k-2}(A,\boldsymbol{v},\delta,\eta)$ is Euclidean self-orthogonal. For any $f(x)\in \mathcal{P}_{k,\eta}$, let $h(x)=f(x)g(x)=\sum\limits_{i=0}^{m}h_ix^i,$ then we have $\deg(h(x))\leq m$. For any $\mathbf{c}=(v_1f(\alpha_1),\dots,v_nf(\alpha_n),f_{k-1},f_{k-2}+f_{k-1}\delta )\in C$, by condition $(1)$,  we have
$$v_if(\alpha_i)=w_ig(\alpha_i)f(\alpha_i)=w_ih(\alpha_i), ~\text{for}~ 1\leq i\leq n.$$
Comparing the coefficients of $x^m$, $x^{m-1}$ and $x^{m-2}$ in the two forms of $h(x)$, we obtain 
$$h_m=\eta f_{k-2}g_{n-2k+1}, h_{m-1}=\eta f_{k-2}g_{n-2k}+f_{k-1}g_{n-2k+1},~\text{and}~ h_{m-2}=f_{k-2}g_{n-2k+1}+\eta f_{k-2}g_{n-2k-1}+f_{k-1}g_{n-2k}.$$
By condition $(2)$, we have
$$-\eta L(h)-h_m=f_{k-2}+f_{k-1}\delta  ~\text{and} ~\delta\eta L(h)-h_{m-1}+(\delta-\sigma_1)h_m=f_{k-1}.$$ Based on the above discussion, 
$$\mathbf{c}=(w_1h(\alpha_1),\dots,w_nh(\alpha_n),\delta\eta L(h)-h_{m-1}+(\delta-\sigma_1)h_m, -\eta L(h)-h_m)\in \mathrm{TGRL}_{k,k-2}(A,\boldsymbol{v},\delta,\eta)^{\perp},$$
which implies that $\mathrm{TGRL}_{k,k-2}(A,\boldsymbol{v},\delta,\eta)$ is Euclidean self-orthogonal.
\end{proof}
\begin{remark}
According to Theorems \ref{th not so} and \ref{th k-2 so}, except for a few cases, TGRL codes can be Euclidean self-orthogonal only when $l=k-2$. Furthermore, the above necessary and sufficient condition in Theorem \ref{th k-2 so} for Euclidean self-orthogonality shows that the Roth–Lempel codes cannot be self-orthogonal, whereas suitably chosen twists yield codes with this property. In view of these two observations, we therefore focus on the case $l=k-2$ in what follows.
\end{remark}
 Based on the above theorem, we constuct several families of MDS Euclidean self-orthogonal TGRL codes below.
\begin{lemma}\cite{Lei-Gu-Zhang}\label{lemma MDS}
Suppose $k$ is an integer satisfying $3\leq k<n$. Let $A=\{\alpha_1,\alpha_2,\dots,\alpha_n\}\subseteq\mathbb{F}_q$ with distinct elements $\alpha_1,\dots,\alpha_n$, $\boldsymbol{v}=(v_1,\dots,v_n)\in(\mathbb{F}_q^{*})^n$, and let $\delta,\eta\in\mathbb{F}_q$.
Then $\mathrm{TGRL}_{k,k-2}(A,\boldsymbol{v},\delta,\eta)$ is an MDS code if and only if $\eta\notin A_k^{\prime}\cup A_{k-1}^{\prime}$ and $\delta\eta(\sigma_2(E)-\sigma_1(E)^2)+\sigma_1(E)-\delta\neq0$.
\end{lemma}	
First, we construct a family of MDS Euclidean self-orthogonal TGRL codes by taking the evaluation set to be a union of distinct cosets of a multiplicative subgroup. Suppose that $q=r^2$, where $r$ is an odd prime power. Let $m\geq 3$ be an integer satisfying $m\mid (r-1)$, and let $M$ be the multiplicative subgroup of $\mathbb{F}_r^{*}$ of order $m$. Let $s$ be an even integer with $1\leq s\leq \frac{r-1}{m}$, and let $b_1,b_2,\dots,b_s$ be representatives of $s$ distinct cosets of $M$ in $\mathbb{F}_r^{*}$. For any $1\leq j\leq s$, let 
$$H_j=b_jM, ~ D_j=mb_j^m\prod\limits_{h=1,h\neq j}^{s}(b_j^m-b_h^m),$$
then we have $|H_j|=m$ and $H_i\cap H_j=\emptyset$ for any $1\leq i<j\leq s$.
Based on the above notation, we obtain the following result.
\begin{theorem}\label{th gouzao1}
Suppose that $q=r^2$, where $r$ is an odd prime power. Let $m\geq 3$ be an integer satisfying $m\mid (r-1)$ and $s$ be a positive even integer with $s\leq \frac{r-1}{m}$. Let
$$A=\bigcup\limits_{j=1}^sH_j=\{\alpha_1,\alpha_2,\dots,\alpha_n\},$$
where $n=sm$. Suppose that $4\leq k\leq \frac{n-4}{2}$. Let $\mu\in \mathbb{F}_r^{*}$ be a non-square element  with $\mu\neq -1$.  Choose $\delta\in\mathbb{F}_q\backslash\mathbb{F}_r$ such that $\delta^2=\mu$, and let $\eta=\delta^{-1}$. For each $1\leq j\leq s$ and $\alpha_i\in H_j$, let 
$v_i=\sqrt{-\frac{1+\mu}{D_j}}\alpha_i^{\frac{n}{2}-k-1}(\alpha_i^2+\lambda\alpha_i+\lambda_2-\delta),$
where $\lambda=\frac{\mu}{2(1+\mu)}$ and $\lambda_2=\frac{\mu(4+3\mu)}{8(1+\mu)^2}$. Then $\mathrm{TGRL}_{k,k-2}(A,\boldsymbol{v},\delta,\eta)$ is an $[sm+2,k,sm-k+3]$ MDS Euclidean self-orthogonal code.
\end{theorem}
\begin{proof}
Because $q=r^2$, every element of $\mathbb{F}_r$ is a square element in $\mathbb{F}_q$. Furthermore, since $\mu$ is a non-square element in $\mathbb{F}_r^{*}$, there exists some $\delta\in\mathbb{F}_q\backslash\mathbb{F}_r$ such that $\delta^2=\mu$. Note that $D_j\in \mathbb{F}_r^{*}$ and $\mu\neq -1$, we have $-\frac{1+\mu}{D_j}$ is a square in $\mathbb{F}_q^{*}$. Moreover, since $\alpha_i,\lambda,\lambda_2\in\mathbb{F}_r$ and $\delta\notin \mathbb{F}_r$, we have 
$$\alpha_i^2+\lambda\alpha_i+\lambda_2+\delta\neq 0.$$
Hence, $v_i\in\mathbb{F}_q^{*}$ for all $1\leq i\leq n$.

Let $P_A(x)=\prod\limits_{\alpha\in A}(x-\alpha)$, then we obtain $P_A(x)=\prod\limits_{j=1}^s\prod\limits_{\alpha\in H_j}(x-\alpha)=\prod\limits_{j=1}^s(x^m-b_j^m)$. Since $m\geq 3$, we have $\deg(P_A(x)-x^n)\leq n-m\leq n-3$, which implies that $\sigma_1=\sigma_2=0$.
For any $1\leq j\leq s$ and $\alpha_i\in H_j$, we have
\begin{equation}	
u_i=\frac{1}{P_A^{\prime}(\alpha_i)}=
\frac{1}{
m\alpha_i^{m-1}\prod\limits_{h=1,h\neq j}^s(\alpha_i^m-b_h^m)}=\frac{\alpha_i}{D_j}.	\label{eq ui}
\end{equation}	
Let $g(x)=-(1+\mu)x^{n-2k-3}(x^2+\lambda x+\lambda_2-\delta)^2$, then we have $g(x)\in\mathbb{F}_q[x]$ and $\deg(g(x))=n-2k+1$. By Eq. \eqref{eq ui}, we obtain 
$$u_ig(\alpha_i)=-\frac{\alpha_i}{D_j}(1+\mu)\alpha_i^{n-2k-3}(\alpha_i^2+\lambda\alpha_i+\lambda_2-\delta)^2=v_i^2.$$
Writing $g(x)=\sum\limits_{i=0}^{n-2k+1}g_ix^i$. Since $\sigma_1=\sigma_2=0$, we obtain $g_{n-2k+1}=-(1+\mu)=-(1+\delta^2)$, $g_{n-2k}=-2(1+\mu)\lambda=(1+\delta^2)\sigma_1(A)-\frac{\delta}{\eta}$ and $g_{n-2k-1}=-(1+\mu)(\lambda^2+2\lambda_2-2\delta)=(1+\delta^2)(\frac{2}{\eta}-\sigma_2)+\frac{\delta\sigma_1}{\eta}-\frac{1}{\eta^2}$. By Theorem \ref{th so}, we have $\mathrm{TGRL}_{k,k-2}(A,\boldsymbol{v},\delta,\eta)$ is an $[sm+2,k,sm-k+3]$ Euclidean self-orthogonal code.

On the other hand, since $A\subseteq \mathbb{F}_r^{*}$, we have $A_k^{\prime}\cup A_{k-1}^{\prime}\subseteq \mathbb{F}_r$. Together with $\eta=\delta^{-1}\notin \mathbb{F}_r$, we obtain $$\eta\notin A_k^{\prime}\cup A_{k-1}^{\prime}.$$
Furthermore, for any subset $E\subseteq A$ with $|E|=k-1$, we have
$$\delta\eta(\sigma_2(E)-\sigma_1(E)^2)+\sigma_1(E)-\delta=\sigma_2(E)-\sigma_1(E)^2+\sigma_1(E)-\delta\neq 0,$$
 where the last inequality follows from $\sigma_1(E),\sigma_2(E)\in\mathbb{F}_r$ and $\delta\notin \mathbb{F}_r$. By Lemma \ref{lemma MDS}, $\mathrm{TGRL}_{k,k-2}(A,\boldsymbol{v},\delta,\eta)$ is an $[sm+2,k,sm-k+3]$ MDS Euclidean self-orthogonal code.
\end{proof}
Next, we construct a family of MDS Euclidean self-orthogonal TGRL codes by taking the evaluation set to be a union of additive cosets of a linear subspace.
Suppose that $q=r^2=p^{2m}$, where $p$ is an odd prime. Let $V$ be a $t$-dimensional $\mathbb{F}_p$-subspace of $\mathbb{F}_r$, where $1\leq t\leq m$ and $p^t\geq 5$. Define $$P_V(x)=\prod\limits_{\alpha\in V}(x-\alpha),$$
it follows from Lemma \ref{lemma p-poly} that $P_V(x)$ is a $p$-linearized polynomial and its formal derivative $P_V^{\prime}(x)$ is a nonzero constant $c$. 
Let $s$ be an odd integer with $1\leq s\leq m^{m-t}$, and let $b_1,b_2,\dots,b_s$ be representatives of $s$ distinct additive cosets of $V$ in $\mathbb{F}_r$. For $1\leq j\leq s$, let
$$H_j=b_j+V,~ ~D_j=c\prod\limits_{h=1,h\neq j}^sP_V(b_j-b_h)$$ 
then we have $|H_j|=p^t$ and $H_i\cap H_j=\emptyset$ for any $1\leq i<j\leq s$.
Based on the above notation, we give the following theorem.
\begin{theorem}\label{th gouzao2}
Suppose that $q=r^2=p^{2m}$, where $p$ is an odd prime. Let  $1\leq t\leq m$ be an integer satisfying $p^t\geq 5$, and let $s$ be an odd integer with $1\leq s\leq m^{m-t}$. Choose
$$ A=\bigcup\limits_{j=1}^sH_j=\{\alpha_1,\dots,\alpha_n\},$$
where $n=sp^t$. Suppose that $4\leq k\leq\frac{n-3}{2}$ and denote $e=\frac{n-2k+1}{2}$. Let $\mu\in \mathbb{F}_r^{*}$ be a non-square element  with $\mu\neq -1$.  Choose $\delta\in\mathbb{F}_q\backslash\mathbb{F}_r$ such that $\delta^2=\mu$, and let $\eta=\delta^{-1}$. For any $1\leq j\leq s$ and $\alpha_i\in H_j$, let 
$v_i=\sqrt{-\frac{1+\mu}{D_j}}F(\alpha_i),$
where 
$$F(x)=
\begin{cases}
	x^2+\lambda x+\lambda_2-\delta, & e=2,\\
	x^{e}+\lambda x^{e-1}+(\lambda_2-\delta)x^{e-2}+1, & e\geq 3,
\end{cases}	
$$
with $\lambda=\frac{\mu}{2(1+\mu)}$ and $\lambda_2=\frac{\mu(4+3\mu)}{8(1+\mu)^2}$.
Then $\mathrm{TGRL}_{k,k-2}(A,\boldsymbol{v},\delta,\eta)$ is an $[sp^t+2,k,sp^t-k+3]$ MDS Euclidean self-orthogonal code.
\end{theorem}
\begin{proof}
Since $q=r^2$, similar to the proof of Theorem \ref{th gouzao1}, there exists some $\delta\in\mathbb{F}_q\backslash\mathbb{F}_r$ such that $\delta^2=\mu$. Note that $D_j\in \mathbb{F}_r^{*}$ and $\mu\neq -1$, so $-\frac{1+\mu}{D_j}$ is a square in $\mathbb{F}_q^{*}$. Moreover, since both $s$ and $p$ are odd and $4\leq k\leq\frac{n-3}{2}$, we have $e=\frac{n-2k+1}{2}\geq 2$. For any $0\neq \alpha_i\in A$, we obtain $F(\alpha_i)+\delta\alpha_i^{e-2}\in\mathbb{F}_r$. Since $\delta\notin \mathbb{F}_r$ and $\alpha_i^{e-2}\in\mathbb{F}_r^{*}$, it follows that $F(\alpha_i)\neq 0$. Furthermore,  $F(0)=\frac{\mu(4+3\mu)}{8(1+\mu)^2}-\delta$ when $e=2$, and $F(0)=1$ when $e\geq 3$. Hence, $v_i\in\mathbb{F}_q^{*}$ for all $1\leq i\leq n$.

Let $P_A(x)=\prod\limits_{\alpha\in A}(x-\alpha)$, then we obtain $P_A(x)
=\prod\limits_{j=1}^sP_V(x-b_j)=\prod\limits_{j=1}^s(P_V(x)-P_V(b_j))$. Note that $P_V^{\prime}(x)=c$ is a nonzero constant, so for any $\alpha_i\in H_j$, we have
\begin{equation*}
P_A^{\prime}(\alpha_i)=c\prod\limits_{h=1,h\neq j}^s(P_V(b_j)-P_V(b_h))=c\prod\limits_{h=1,h\neq j}^sP_V(b_j-b_h)=D_j.
\end{equation*}
Thus,
\begin{equation}
u_i=\frac{1}{P_A^{\prime}(\alpha_i)}=\frac{1}{D_j}.	\label{u_i2}
\end{equation}
Since $p^t\geq 5$, we have $\deg(P_A(x)-x^n)\leq n-p^t+p^{t+1}\leq n-3$, which implies that $\sigma_1=\sigma_2=0$. Let 
$$g(x)=-(1+\mu)F(x)^2,$$ then $g(x)\in\mathbb{F}_q[x]$ and $\deg(g(x))=n-2k+1$. By Eq. \eqref{u_i2}, we have $u_ig(\alpha_i)=-\frac{1+\mu}{D_j}F(\alpha_i)^2=v_i^2$. Writing $g(x)=\sum\limits_{i=0}^{n-2k+1}g_ix^i$. Since $\sigma_1=\sigma_2=0$, we get $g_{n-2k+1}=-(1+\mu)=-(1+\delta^2)$, $g_{n-2k}=-2(1+\mu)\frac{\mu}{2(1+\mu)}=(1+\delta^2)\sigma_1-\frac{\delta}{\eta}$ and $g_{n-2k-1}=-(1+\mu)(\frac{\mu^2}{4(1+\mu)^2}+\frac{\mu(4+3\mu)}{4(1+\mu)^2}-2\delta)=(1+\delta^2)(\frac{2}{\eta}-\sigma_2)+\frac{\delta\sigma_1}{\eta}-\frac{1}{\eta^2}$. By Theorem \ref{th so}, $\mathrm{TGRL}_{k,k-2}(A,\boldsymbol{v},\delta,\eta)$ is an $[sp^t+2,k,sp^t-k+3]$ Euclidean self-orthogonal code. 

Similarly to the proof of Theorem \ref{th gouzao1}, we can obtain $\eta\notin A_k^{\prime}\cup A_{k-1}^{\prime}$ and $\delta\eta(\sigma_2(E)-\sigma_1(E)^2)+\sigma_1(E)-\delta\neq 0$. By Lemma \ref{lemma MDS}, $\mathrm{TGRL}_{k,k-2}(A,\boldsymbol{v},\delta,\eta)$ is an $[sp^t+2,k,sp^t-k+3]$ MDS Euclidean self-orthogonal code.
\end{proof}	
\vspace{-9mm}
\begin{remark}
The MDS Euclidean self-orthogonal codes over $\mathbb{F}_q$ from \cite{YangS-WangJL-WuYS} have lengths at most $\sqrt{q}$. However, the MDS Euclidean self-orthogonal codes constructed in the Theorems \ref{th gouzao1} and \ref{th gouzao2}, attain lengths  $\sqrt{q}+1$ and $\sqrt{q}+2$, respectively.
\end{remark}	
\vspace{-6mm}
\section{Criteria For the Twisted Roth-Lempel Code To Be NMDS and MDS}
In this section, we focus on the case $l=k-2$. Without loss of generality, we assume $\boldsymbol{v}=(1,1,\dots,1)$ since equivalent codes have the same NMDS property and weight distribution. In addition, we always assume that $\eta\notin A_k^{\prime}\cup A_{k-1}^{\prime}$, which implies that the punctured code of $\mathrm{TGRL}_{k,k-2}(A,\boldsymbol{1},\delta,\eta)$ on the $(n+2)$-th coordinate is MDS\cite{LiY-ZhuSX-2025}. Under these assumptions, we show that the code $\mathrm{TGRL}_{k,k-2}(A,\boldsymbol{1},\delta,\eta)$  is either MDS or NMDS, and  give a necessary and sufficient condition for $\mathrm{TGRL}_{k,k-2}(A,\boldsymbol{1},\delta,\eta)$ to be MDS and NMDS, respectively.

Suppose $k$ is an integer satisfying $3\leq k\leq n-3$. Let $A=\{\alpha_1,\alpha_2,\dots,\alpha_n\}\subseteq\mathbb{F}_q$ with distinct elements $\alpha_1,\dots,\alpha_n$, and let $\delta,\eta\in \mathbb{F}_q^{*}$.
Recall that $\mathrm{TGRL}_{k,k-2}(A,\boldsymbol{1},\delta,\eta)$ has the  following generator matrix of the form
$$
G=\left(
\begin{array}{ccccc}
\alpha_1^{k-1}&\cdots&\alpha_n^{k-1}&1&\delta \\
(\alpha_1^{k-2}+\eta\alpha_1^{k}) & \cdots&(\alpha_n^{k-2}+\eta\alpha_n^{k})&0&1\\
\alpha_1^{k-3}&\cdots&\alpha_n^{k-3}&0&0\\
\vdots&\ddots&\vdots&\vdots&\vdots\\
\alpha_1 &\cdots&\alpha_n&0&0\\
1&\cdots& 1&0&0     
\end{array}\right).
$$
Any two columns of $G$ are linearly independent and thus we can regard the column set of $G$ as a point set $S$ in $\mathrm{PG}(k-1,q)$, where $S=\{\mathbf{g}_1,\mathbf{g}_2,\dots,\mathbf{g}_{n+1},\mathbf{g}_{n+2}\}$. Let $\boldsymbol{\mu}=(\mu_1,\mu_2,\dots,\mu_{k})$ be a nonzero vector of $\mathbb{F}_q^{k}$. Define the hyperplane $H_{\boldsymbol{\mu}}$ to be the zero set of the homogeneous polynomial $\mu_1x_1+\mu_2x_2+\cdots+\mu_kx_k\in\mathbb{F}_q[x_1,x_2,\dots,x_k]$.
\begin{lemma}\cite{SB-2015}
Let $\boldsymbol{\mu}=(\mu_1,\mu_2,\dots,\mu_{k})$ be a nonzero vector of $\mathbb{F}_q^{k}$ and $S=\{\mathbf{g}_1,\mathbf{g}_2,\dots,\mathbf{g}_{n+1},\mathbf{g}_{n+2}\}$. The codeword $\boldsymbol{\mu}G$ has weight $i$ if and only if the hyperplane $H_{\boldsymbol{\mu}}$ in $\mathrm{PG}(k-1,q)$ contains $n+2-i$ points of $S$, i.e., $|H_{\boldsymbol{\mu}}\cap S|=n+2-\mathrm{wt}(\boldsymbol{\mu}G)$. Especially, let $A_i$ be the number of codewords with weight $i$ in $C$ with $1\leq i\leq n$, then $A_i=|\{\boldsymbol{\mu}\in\mathbb{F}_q^k\backslash\{\mathbf{0}\}:|H_{\boldsymbol{\mu}}\cap S|=n+2-i\}|$. 
\label{lemma A_i}
\end{lemma}
When $k\geq 3$, we have the following lemma.
\begin{lemma}\cite{HanD-ZhangH-2023}
The code $C$ is NMDS if and only if the following hold
\begin{enumerate}
	\item any $k-1$ columns of $G$ are linearly independent.
	\item $|(H_{\mathbf{u}}\cap S)|=k$ for some nonzero $\mathbf{u}\in \mathbb{F}_q^{k}$.
	\item $|(H_{\mathbf{v}}\cap S)|\leq k$ for any nonzero $\mathbf{v}\in \mathbb{F}_q^{k}$.
\end{enumerate}	
\label{lemma NMDSpanding}
\end{lemma}
			
For $A=\{\alpha_1,\alpha_2,\dots,\alpha_n\}\subseteq \mathbb{F}_q$ with distinct elements $\alpha_1,\dots,\alpha_n$ and $\delta,\eta\in\mathbb{F}_q^{*}$, we define $$N_{f,k-1}(A)=|\{E\subseteq A: |E|=k-1 ~\text{and} ~f(E)=0\}|,$$ where $f(E)=\delta\eta(\sigma_2(E)-\sigma_1(E)^2)+\sigma_1(E)-\delta$. The following theorem is  key to showing that $\mathrm{TGRL}_{k,k-2}(A,\boldsymbol{1},\delta,\eta)$  is NMDS and to determining its weight distribution.
\begin{theorem}
Suppose $\eta\notin A_k^{\prime}\cup A_{k-1}^{\prime}$.
Let $\boldsymbol{\mu}=(\mu_1,\mu_2,\dots,\mu_{k})$ be a nonzero vector in $\mathbb{F}_q^{k}$ and $H_{\boldsymbol{\mu}}(x)=\mu_1x^{k-1}+\mu_2(x^{k-2}+\eta x^{k})+\mu_3x^{k-3}+\cdots+\mu_{k-1}x+\mu_{k}$. Denote by $H_{\boldsymbol{\mu}}$ the hyperplane in $\mathrm{PG}(k-1,q)$ . Then $|(H_{\boldsymbol{\mu}}\cap S)|=k$ if and only if  $H_{\boldsymbol{\mu}}(x)$ has exactly $k-1$ distinct roots in $A$, which form a subset $E$ such that
$$\delta \eta\left(\sigma_2(E)-\sigma_1(E)^2\right)+\sigma_1(E)-\delta=0.$$  
Furthermore, 
$$A_{n+2-k}=A_k^{\perp}=(q-1)N_{f,k-1}(A).$$
\label{lemma zhongyaoyinli}
\end{theorem}
\vspace{- 10mm}
\begin{proof}
				
\textbf{Necessity}:
Suppose $|H_{\boldsymbol{\mu}}\cap S|=k$. Since the first $n+1$ columns of $G$ generate an MDS code, we have $|H_{\boldsymbol{\mu}}\cap (S\backslash \{\mathbf{g}_{n+2}\})|\leq k-1$, which implies that $|H_{\boldsymbol{\mu}}\cap S|=k$ if and only if 
$$\mathbf{g}_{n+2}\in H_{\boldsymbol{\mu}}, ~ \text{and}~ |H_{\boldsymbol{\mu}}\cap (S\backslash \{\mathbf{g}_{n+2}\})|=k-1,$$
i.e., $\delta \mu_1+\mu_2=0$ and $H_{\mathbf{\mu}}\cap (S\backslash \{\mathbf{g}_{n+2}\})=\{\mathbf{g}_{i_1},\mathbf{g}_{i_2},\dots,\mathbf{g}_{i_{k-1}}\}$ with $1\leq i_1<i_2<\cdots<i_{k-1}\leq n+1$.
				
If $i_{k-1}=n+1$, then $\mu_1=0$, thus $\mu_2=0$, which implies that $H_{\boldsymbol{\mu}}(x)$ has at most $k-3$ roots in $\mathbb{F}_q$. Now $|H_{\boldsymbol{\mu}}\cap S|\leq (k-3)+2=k-1$, which is a contradiction.
\par
If $i_{k-1}<n+1$, then $\mu_1\neq 0$ and $\mu_2\neq 0$. Let $\mathcal{T}$ be  the multiset of all roots of $H_{\boldsymbol{\mu}}(x)$, counted with multiplicity. Now $\mathcal{T}=\{\alpha_{i_1},\alpha_{i_2},\dots,\alpha_{i_{k-1}},b\}$, where $b\notin A\backslash\{\alpha_{i_1},\alpha_{i_2},\dots,\alpha_{i_{k-1}}\}$ and $1\leq i_1<i_2<\cdots<i_{k-1}\leq n$.
Thus,
$$H_{\boldsymbol{\mu}}(x)=\eta \mu_2(x-\alpha_{i_1})(x-\alpha_{i_2})\cdots (x-\alpha_{i_{k-1}})(x-b).$$
By comparing the coefficients of $x^{k-1}$ and $x^{k-2}$, we  derive that 
$\mu_1=-\mu_2\eta (\sum\limits_{j=1}^{k-1}\alpha_{i_j}+b)$ and $\eta \mu_2\sigma_2(\mathcal{T})=\mu_2$.
By $\delta \mu_1+\mu_2=0$ and $\delta,\eta\in\mathbb{F}_q^{*}$,  we have $$\sigma_1(\mathcal{T})=\sum\limits_{j=1}^{k-1}\alpha_{i_j}+b=\frac{1}{\delta \eta} ~\text{and}~\sigma_2(\mathcal{T})=\frac{1}{\eta}.$$
Choose $E=\{\alpha_{i_1},\alpha_{i_2},\dots,\alpha_{i_{k-1}}\}\subseteq A$ with $1\leq i_1<i_2<\cdots<i_{k-1}\leq n$, we obtain $|E|=k-1$,
$$\sigma_1(E)+b=\frac{1}{\delta\eta}, ~\text{and }\sigma_2(E)+b\sigma_1(E)=\frac{1}{\eta},$$
which implies that $\delta \eta\left(\sigma_2(E)-\sigma_1(E)^2\right)+\sigma_1(E)-\delta=0$.

\textbf{Sufficiency}:
Assume that there exists a subset $E\subseteq A$ with $|E|=k-1$ such that
\begin{equation}
\delta \eta\left(\sigma_2(E)-\sigma_1(E)^2\right)+\sigma_1(E)-\delta=0.	
\label{eq E tiaojian}
\end{equation}
Let $E=\{\alpha_{i_1},\alpha_{i_2},\dots,\alpha_{i_{k-1}}\}\subseteq A$, where $1\leq i_1<i_2<\cdots<i_{k-1}\leq n$. 
Since the first $n+1$ columns of $G$ generate an MDS code, we have $\mathrm{rank}(\mathbf{g}_{i_1},\mathbf{g}_{i_2},\dots,\mathbf{g}_{i_{k-1}})=k-1.$ Thus, the homogeneous linear system $(\mu_1,\mu_2\dots,\mu_k)(\mathbf{g}_{i_1},\mathbf{g}_{i_2},\dots,\mathbf{g}_{i_{k-1}})=\mathbf{0}$ has exactly $q-1$ nonzero solutions in $\mathbb{F}_q^k$. For any such nonzero solution $\boldsymbol{\mu}=(\mu_1,\mu_2,\dots,\mu_k)\in\mathbb{F}_q^k$, we have $H_{\boldsymbol{\mu}}(\alpha_{i_j})=0$ for any $1\leq j\leq k-1$. Hence,
\begin{align*}
H_{\boldsymbol{\mu}}(x)&=\mu_1x^{k-1}+\mu_2(x^{k-2}+\eta x^{k})+\mu_3x^{k-3}+\cdots+\mu_{k-1}x+\mu_{k}\\
&=(x-\alpha_{i_1})(x-\alpha_{i_2})\cdots (x-\alpha_{i_{k-1}})(c_0+c_1x),
\end{align*}
where $c_0,c_1\in\mathbb{F}_q$. By comparing the coefficients of $x^{k}$ and $x^{k-1}$, we  obtain $c_0=\mu_1+\eta\mu_2\sigma_1(E)$ and $c_1=\eta\mu_2$, implying $H_{\boldsymbol{\mu}}(x)=(\mu_1+\eta\mu_2\sigma_1(E)+\eta\mu_2x)\prod\limits_{j=1}^{k-1}(x-\alpha_{i_j})$. Comparing the coefficients of $x^{k-2}$, we obtain $\mu_2=c_1\sigma_2(E)-c_0\sigma_1(E)$. By  Eq. \eqref{eq E tiaojian}, we have
\begin{equation}
(\delta\mu_1+\mu_2)(1-\eta(\sigma_2(E)-\sigma_1(E)^2))=0.
\label{eq delta mu}
\end{equation} 
Let $f(x)=\eta(x+\sigma_1(E))\prod\limits_{\alpha\in E}(x-\alpha)\in \mathbb{F}_q[x]$. If $1-\eta(\sigma_2(E)-\sigma_1(E)^2)=0$, then $f(x)=\eta x^k+x^{k-2}+\cdots+(-1)^{k-1}\sigma_1(E)\sigma_{k-1}(E)$, which implies that $$\mathbf{c}=(f(\alpha_1),f(\alpha_2),\dots,f(\alpha_n),0)\in C^{\prime},$$
where $C^{\prime}$ is the punctured code of $\mathrm{TGRL}_{k,k-2}(A,\boldsymbol{1},\delta,\eta)$ on the $(n+2)$-th coordinate.
Since $f(\alpha_{i_j})=0$ for $1\leq j\leq k-1$, we obtain $\mathrm{wt}(\boldsymbol{c})\leq n-(k-1)=n-k+1$, which contradicts the fact that $D$ is MDS. By Eq. \eqref{eq delta mu}, we have $\delta \mu_1+\mu_2=0$, i.e.,  $\mathbf{g}_{n+2}\in H_{\boldsymbol{\mu}}$. 
Since $\mu_2\neq 0$, we have $\mathbf{g}_{n+1}\notin H_{\boldsymbol{\mu}}$, which implies that $H_{\boldsymbol{\mu}}\cap S=\{\mathbf{g}_{i_1},\mathbf{g}_{i_2},\dots,\mathbf{g}_{i_{k-1}},\mathbf{g}_{n+2}\}$. Thus, there are exactly $q-1$ nonzero $\boldsymbol{\mu}\in\mathbb{F}_q^k$ such that $|H_{\boldsymbol{\mu}}\cap S|=k$.
Furthermore, it follows from Lemma \ref{lemma A_i} that
$$A_{n+2-k}=|\{\boldsymbol{\mu}\in\mathbb{F}_q^k\backslash\{\mathbf{0}\}:|H_{\boldsymbol{\mu}}\cap S|=k\}|=(q-1)N_{f,k-1}(A).$$
\end{proof}
\begin{theorem}\label{th NMDS chongyao}
Suppose $k$ is an integer satisfying $3\leq k\leq n-3$. 
Let $A=\{\alpha_1,\alpha_2,\dots,\alpha_n\}\subseteq\mathbb{F}_q$ with distinct elements $\alpha_1,\dots,\alpha_n$, and  let $\delta,\eta\in\mathbb{F}_q^{*}$ with $\eta\notin A_k^{\prime}\cup A_{k-1}^{\prime}$.
Then the code $\mathrm{TGRL}_{k,k-2}(A,\boldsymbol{1},\delta,\eta)$ is an NMDS code if and only if there exists a subset $E \subseteq A$ with $|E|=k-1$ such that
$$ \delta \eta\left(\sigma_2(E)-\sigma_1(E)^2\right)+\sigma_1(E)-\delta=0.$$    
\end{theorem}
\begin{proof}
\textbf{Necessity:} If the code $\mathrm{TGRL}_{k,k-2}(A,\boldsymbol{1},\delta,\eta)$ is an NMDS code, then Lemma \ref{lemma NMDSpanding} implies that there exists a nonzero $\boldsymbol{\mu}\in\mathbb{F}_q^{k}$ such that $|H_{\boldsymbol{\mu}}\cap S|=k$. By Theorem \ref{lemma zhongyaoyinli}, there exists $E\subseteq A$ of size $k-1$ such that
$$\delta \eta\left(\sigma_2(E)-\sigma_1(E)^2\right)+\sigma_1(E)-\delta=0.$$  

\textbf{Sufficiency:} Since the first $n+1$ columns of $G$ generate an MDS code, we have $|H_{\mathbf{v}}\cap S|\leq k$ for any nonzero $\mathbf{v}\in \mathbb{F}_q^{k}$.  If there exists a subset $E \subseteq A$ with $|E|=k-1$ such that
$ \delta \eta\left(\sigma_2(E)-\sigma_1(E)^2\right)+\sigma_1(E)-\delta=0.$
By Theorem\ref{lemma zhongyaoyinli}, there exists a nonzero $\boldsymbol{\mu}=(\mu_1,\mu_2,\dots,\mu_{k})\in\mathbb{F}_q^{k}$ such that $|H_{\boldsymbol{\mu}}\cap S|=k$.
To prove $\mathrm{TGRL}_{k,k-2}(A,\boldsymbol{1},\delta,\eta)$ is NMDS, it suffices to show that any $k-1$ columns of $G$ are linearly independent, i.e., $\mathrm{rank}(\mathbf{g}_{i_1},\mathbf{g}_{i_2},\dots,\mathbf{g}_{i_{k-1}})=k-1$ with $1\leq i_1< i_2<\cdots <i_{k-1}\leq n+2$.
\begin{itemize}
	\item If $i_{k-1}\leq n+1$, then $\mathrm{rank}(\mathbf{g}_{i_1},\mathbf{g}_{i_2},\dots,\mathbf{g}_{i_{k-1}})=k-1$, since $D$ is MDS.
	\item If $i_{k-1}= n+2$, $i_{k-2}=n+1$, then we have
	\begin{align*}    &\mathrm{rank}(\mathbf{g}_{i_1},\mathbf{g}_{i_2},\dots,\mathbf{g}_{i_{k-1}})
	= \mathrm{rank}\begin{pmatrix}
	\alpha_{i_1}^{k-3}&\alpha_{i_2}^{k-3}&\cdots&\alpha_{i_{k-3}}^{k-3}\\
	\alpha_{i_1}^{k-4}&\alpha_{i_2}^{k-4}&\cdots&\alpha_{i_{k-3}}^{k-4}\\
	\vdots&\vdots&\ddots&\vdots\\
	1&1&\cdots&1
	\end{pmatrix}+2
	=k-1.
	\end{align*}
	\item If $i_{k-1}= n+2$, $i_{k-2}\leq n$, let $\mathbf{g}_{n+2}=\sum\limits_{j=1}^{k-2} c_j g_{i_j}$, then 
	$$
	\left(\begin{array}{ccc}\alpha_{i_1}^{k-3} & \cdots & \alpha_{i_{k-2}}^{k-3} \\ \alpha_{i_1}^{k-4} & \cdots & \alpha_{i_{k-2}}^{k-4} \\ \vdots & & \vdots \\ 1 & \cdots & 1\end{array}\right)
	\left(\begin{array}{c}
	c_1\\
	c_2\\
	\vdots\\
	c_{k-2}
	\end{array}
	\right)=0,
	$$
  which implies that $c_1=c_2=\cdots=c_{k-2}=0$. Thus,
	$\mathbf{g}_{n+2} \notin \operatorname{span}\left\{\mathbf{g}_{i_1}, \ldots, \mathbf{g}_{i_{k-2}}\right\}$, i.e., $\mathrm{rank}(\mathbf{g}_{i_1},\mathbf{g}_{i_2},\dots,\mathbf{g}_{i_{k-1}})=k-1$.
	\end{itemize}
\end{proof}
 According to Theorem \ref{th NMDS chongyao}, we obtain the following corollary.
\begin{corollary}
Suppose $k$ is an integer satisfying $3\leq k\leq n-3$. Let 
$A=\{\alpha_1,\alpha_2,\dots,\alpha_n\}\subseteq\mathbb{F}_q$ with distinct elements $\alpha_1,\dots,\alpha_n$, and  let $\delta,\eta\in\mathbb{F}_q^{*}$ with $\eta\notin A_k^{\prime}\cup A_{k-1}^{\prime}$.
Then the code  $\mathrm{TGRL}_{k,k-2}(A,\boldsymbol{1},\delta,\eta)$ is either an MDS or an NMDS code. Furthermore,
\begin{enumerate}
	\item $\mathrm{TGRL}_{k,k-2}(A,\boldsymbol{v},\delta,\eta)$ is an NMDS code if and only if $N_{f,k-1}(A)>0$,
	\item $\mathrm{TGRL}_{k,k-2}(A,\boldsymbol{v},\delta,\eta)$ is an MDS code if and only if $N_{f,k-1}(A)=0$.
\end{enumerate}
\end{corollary}
\begin{remark}
Since the code  $\mathrm{TGRL}_{k,k-2}(A,\boldsymbol{1},\delta,\eta)$ is either an MDS or an NMDS code, we only need to 	dertermine the weight distributions of this code when it is NMDS.
\end{remark}	
\section{Weight Distribution Of TGRL Codes}
In this section, we determine the weight distributions of the NMDS code $\mathrm{TGRL}_{k,k-2}(A,\boldsymbol{1},\delta,\eta)$ by combining Theorem \ref{th NMDS chongyao} with the Li–Wan distinct coordinate sieve and exponential sums.
Throughout this section, we always assume that $q=r^2$, where $r=p^m$ and $p$ is an odd prime. Let $\delta,\eta\in\mathbb{F}_q^{*}$ with $\eta\notin A_k^{\prime}\cup A_{k-1}^{\prime}$.

Let $k$ and $h$ be integers satisfying $3\leq k\leq n-3$ and $1\leq h\leq k-1$. For any $X\subseteq \Omega^{h}$ and $\tau\in S_{h}$, recall that $X_{\tau}$ is the subset of $X$ consisting of all vectors $(x_1,\dots,x_{h})$ such that $x_i=x_j$ whenever $i$ and $j$ lie in the same cycle of $\tau$.  If $X$ is symmetric and $\tau_1,\tau_2\in S_{h}$ are conjugate, then we have $|X_{\tau_1}|=|X_{\tau_2}|$. Since only the cardinality of $X_{\tau}$ is required below, it suffices to consider one representative from each conjugacy class. Furthermore, two permutations in $S_{h}$ are conjugate if and only if they have the same cycle type. Thus, 
let $\mathcal{P}_{h}$ be the set of all integer partitions of $h$, i.e.,
$$\mathcal{P}_{h}=\bigcup_{s=1}^{h}\{(a_1,a_2,\dots,a_s)\in\mathbb{Z}^s:a_1\geq a_2\geq \cdots\geq a_s\geq 1 ~\text{and}~\sum\limits_{i=1}^sa_i=h \}.$$
 For any $\lambda=(a_1,a_2,\dots,a_s)\in \mathcal{P}_{h}$, let $\ell(\lambda)=s$ denote its length, and let $\tau_{\lambda}\in S_{h}$ be an arbitrary permutation in the conjugacy class of $ S_{h}$ corresponding to $\lambda$ whose cycle lengths are exactly $a_1,\dots,a_s$, i.e.,
$$\tau_{\lambda}=(i_1i_2\cdots i_{a_1})(j_1j_2\cdots j_{a_2})\cdots(l_1l_2\cdots l_{a_s})\in S_{h},$$ 
where $a_i\geq 1$ for $1\leq i\leq s$. Since conjugate permutations have the same cycle type, the number $m_j(\tau_{\lambda})$ of cycles of length $j$ in $\tau_\lambda$ depends only on $\lambda$ and equals the multiplicity of $j$ in $\lambda$. Define $m_j({\lambda})\triangleq m_j(\tau_{\lambda})=|\{1\leq i\leq s: a_i=j\}|$, then we have $\sum\limits_{j=1}^{h}m_j=s$ and $\sum\limits_{j=1}^{h}jm_j=h$.
If $X$ is symmetric, then $|X_{\tau_{\lambda}}|$ is independent of the choice of $\tau_{\lambda}$. Thus,
we define 
$$|X_{\lambda}|\triangleq |X_{\tau_{\lambda}}|=|\{(x_1,x_2,\dots,x_{h})\in X:x_{i_1}=\cdots =x_{i_{a_1}},\dots,x_{l_1}=\cdots=x_{l_{a_s}}\}|.$$
Using the notation above, we present the following lemma, which plays an important role in determining the weight distribution.  
\begin{lemma}\label{lemma Stirling sum}
Let $h$ be an integer satisfying $1\leq h\leq k-1$.  For any $\lambda=(a_1,a_2,\dots,a_s)\in \mathcal{P}_{h}$, we define $P_{\lambda}=\prod\limits_{i=1}^{\ell({\lambda})}a_i\prod\limits_{j=1}^{h}(m_j(\lambda)!)$. For any positive integer $x\geq h$, we have
$$\sum\limits_{\lambda\in\mathcal{P}_h}\frac{(-1)^{h-\ell(\lambda)}}{P_{\lambda}}x^{\ell(\lambda)-2}=\frac{1}{x^2}\binom{x}{h}.$$
\end{lemma}
\begin{proof}
For any $\lambda=(a_1,a_2,\dots,a_s)\in\mathcal{P}_h$ and any arbitrary choice of $\tau_{\lambda}=(i_1i_2\cdots i_{a_1})(j_1j_2\cdots j_{a_2})\cdots\allowbreak(l_1l_2\cdots l_{a_s})\allowbreak\in S_{h}$, we have $C(\tau_{\lambda})=\frac{h!}{P_{\lambda}}$.Thus, we have
\begin{equation}
	\sum\limits_{\lambda\in \mathcal{P}_{h}}\frac{1}{P_{\lambda}}
	=\frac{1}{h!}\sum\limits_{\lambda\in \mathcal{P}_{h}}C(\tau_{\lambda})=\frac{1}{h!}c(h,s),
	\label{eq Plambda}
\end{equation}
where $c(h,s)$ denotes the signless Stirling number of the first kind, namely, the number of permutations in $S_{h}$ with exactly $s$ cycles.
By Lemma \ref{lemma SNumber},
\begin{equation}\label{eq:fr-cycle}
	\begin{aligned}
		\sum\limits_{\lambda\in \mathcal{P}_{h}}(-1)^{h-\ell(\lambda)}\frac{1}{P_{\lambda}}x^{\ell(\lambda)-2}
		=\frac{1}{h!}\sum\limits_{s=1}^{h}(-1)^{h-s}x^{s-2}c(h,s)
		=\frac{1}{x^2}\binom{x}{h}.
	\end{aligned}
\end{equation}	
\end{proof}
The following Lemma gives an equivalent condition of $\eta\notin A_k^{\prime}\cup A_{k-1}^{\prime}$ as $\eta \in\mathbb{F}_q\backslash \mathbb{F}_r$.
\begin{lemma}
Suppose that $q=r^2$, where $r=p^m$ and $p$ is an odd prime. Let $A=\mathbb{F}_r$ or $\mathbb{F}_r^{*}$ and let $3\leq k\leq |A|-3$. Then $A_k^{\prime}\cup A_{k-1}^{\prime}=\mathbb{F}_r^{*}$. Consequently,, for any $\eta\in \mathbb{F}_q^{*}$, we have
$\eta\notin A_k^{\prime}\cup A_{k-1}^{\prime}$ if and only if $\eta \in\mathbb{F}_q\backslash \mathbb{F}_r$.
\label{lemma dengjia eta}
\end{lemma}
\begin{proof}
Recall that $A_{k}^{\prime}=\{-\frac{1}{\sigma_2(A_k)}:A_k\subseteq A, |A_k|=k\}$ and $A_{k-1}^{\prime}=\{\frac{1}{\sigma_2(A_{k-1})-\sigma_1(A_{k-1})^2}:A_{k-1}\subseteq A, |A_{k-1}|=k-1\}$, it folloows from $A\subseteq\mathbb F_r$ that  $A_k^{\prime}\cup A_{k-1}^{\prime}\subseteq \mathbb{F}_r^{*}$.
It remains to prove the reverse inclusion.

We first claim that for any integer $h$ satisfying
$3\leq h\leq (r-1)/2$, we have
\begin{equation}\label{eq sigma2 surjective}
	\mathbb F_r^*\subseteq
	\{\sigma_2(E):E\subseteq\mathbb F_r^*,\ |E|=h\}.
\end{equation}
Suppose that there exists $b\in\mathbb F_r^*$
such that $\sigma_2(E)\neq b$ for any $E\subseteq \mathbb{F}_r^{*}$ with $|E|=h$. Let $\mathcal Q=\{c^2:c\in\mathbb F_r^*\}$
denote the set of nonzero square elements in $\mathbb F_r$.
For any $c\in\mathbb F_r^*$, let $cE=\{cx:x\in E\}$.
Since $\sigma_2(cE)=c^2\sigma_2(E)$, we have
$\sigma_2(E)\notin b\mathcal Q$.
Let $S\subseteq\mathbb F_r^*$ with $|S|=h-1$, we will show that 
\begin{equation}
\sigma_1(S)(\sigma_1(S)^2+h\sigma_2(S))=0.
\label{eq sigma1,2,S}
\end{equation}
If $\sigma_1(S)=0$, then Eq.\eqref{eq sigma1,2,S} holds trivially. Now suppose that $\sigma_1(S)\neq 0$.
For each $c\in\mathbb F_r^*$, the equation  $\sigma_2(S)+x\sigma_1(S)=bc^2$ has a unique
solution $x=\frac{bc^2-\sigma_2(S)}{\sigma_1(S)}$. For any $y\in\mathbb{F}_r^{*}\backslash S$, since $S\cup \{y\}\subseteq \mathbb{F}_r^{*}$ with $|S\cup \{y\}|$, we have
$\sigma_2(S)+y\sigma_1(S)=\sigma_2(S\cup \{y\})\notin b\mathcal{Q}$. Thus, we have  $x\in S\cup\{0\}$, which implies that 
$
b\mathcal Q\subseteq
\{\sigma_2(S)+x\sigma_1(S):x\in S\cup\{0\}\}.
$
Since $\sigma_1(S)\neq0$ and $|b\mathcal Q|=(r-1)/2\geq h$, we obtain $$b\mathcal Q=
\{\sigma_2(S)+x\sigma_1(S):x\in S\cup\{0\}\}.$$
Hence, we have $0=\sum\limits_{z\in\mathcal{Q}}z=\sum\limits_{x\in S\cup\{0\}}
\bigl(\sigma_2(S)+x\sigma_1(S)\bigr)=h\sigma_2(S)+\sigma_1(S)^2$, implying Eq.\eqref{eq sigma1,2,S} holds. 
Fix an $(h-2)$-subset $T$ of $\mathbb F_r^*$ and consider
the polynomial
\begin{align*}
	g(y)={}&(\sigma_1(T)+y)
	\left((\sigma_1(T)+y)^2+
	h\bigl(\sigma_2(T)+y\sigma_1(T)\bigr)\right).
\end{align*}
By Eq. \eqref{eq sigma1,2,S}, we have $g(y)=0$ for any $y\in\mathbb F_r^*\setminus T$. Note that $|\mathbb {F}_r^*\backslash T|=r-h+1\geq\frac{r+3}{2}>3$, which contradicts the fact that $g(y)$ is a monic polynomial of degree $3$. This proves Eq. \eqref{eq sigma2 surjective}.

If $3\leq k\leq (r-1)/2$, then it follows from Eq. \eqref{eq sigma2 surjective} that $\mathbb F_r^*\subseteq
\{\sigma_2(E):E\subseteq A,\ |E|=k\}.$
By the definition of $A_k^{\prime}$, we have
$A_k^{\prime}=\mathbb F_r^*$.
Next, we consider the case for $(r+1)/2\leq k\leq |A|-3$.  Comparing the coefficients of $x^{r-2}$ and $x^{r-3}$ in $\prod\limits_{\alpha\in\mathbb F_r^*}(x-\alpha)=x^{r-1}-1,$ we obtain $\sigma_1(\mathbb F_r^*)=\sigma_2(\mathbb F_r^*)=0$.
Let $F\subseteq \mathbb F_r^*$ with $|F|=r-k$ and $E=\mathbb F_r^*\backslash F$, we have $\sigma_1(F)=-\sigma_1(E)$ and $\sigma_2(E)+\sigma_1(F)+\sigma_1(E)\sigma_1(F)=\sigma_2(\mathbb F_r^*)=0$, which implies that
$$-\sigma_2(F)=\sigma_2(E)-\sigma_1(E)^2.$$
Since $F\subseteq \mathbb F_r^*$ with $|F|=r-k$ and
$3\leq r-k\leq (r-1)/2$, it follows from Eq.
\eqref{eq sigma2 surjective} that $\mathbb F_r^*\subseteq
\{\sigma_2(E)-\sigma_1(E)^2:E\subseteq A,\ |E|=k-1\}.$
By the definition of $A_{k-1}^{\prime}$, we have
$A_{k-1}^{\prime}=\mathbb F_r^*$.
Combining the two cases, we obtain
$A_k^{\prime}\cup A_{k-1}^{\prime}=\mathbb F_r^*$.
Consequently, for any $\eta\in\mathbb F_q^*$,
$\eta\notin A_k^{\prime}\cup A_{k-1}^{\prime}$ if and only if
$\eta\in\mathbb F_q\setminus\mathbb F_r$.
\end{proof}

\subsection{Weight distribution for NMDS $\mathrm{TGRL}_{k,k-2}(\mathbb{F}_r,\mathbf{1},\delta,\eta)$}
In this subsection, we consider 
$A=\{\alpha_1,\alpha_2,\dots,\alpha_n\}=\mathbb{F}_r$ with  distinct elements $\alpha_1,\dots,\alpha_n$. By Lemma \ref{lemma dengjia eta}, we can always assume that $\eta\in \mathbb{F}_q\backslash \mathbb{F}_r$, which implies that
$\{1,\eta\}$ is a basis of $\mathbb{F}_q$ over $\mathbb{F}_r$. Thus, we can write $\delta^{-1}=u_1+u_2\eta$, where $u_1,u_2\in\mathbb{F}_r$. Let $B=2u_1u_2-1$, 
 $$X=\{(x_1,x_2,\dots,x_{k-1})\in\mathbb{F}_r^{k-1}:\sum\limits_{i=1}^{k-1}x_i=1,\sum\limits_{i=1}^{k-1}x_i^2=B\},$$
and $\overline{X}$ is the subset of $X$ with pairwise distinct coordinates. It is easy to verify that $X$ is symmetric.
According to the Li-Wan distinct coordinate sieve, we can reduce the calculation of $N_{f,k-1}(\mathbb{F}_r)$ to that of $|X_{{\lambda}}|$.
\begin{theorem}
Suppose that $q=r^2$, where $r=p^m$ and $p$ is an odd prime. 
For any $\lambda\in \mathcal{P}_{k-1}$, define $P_{\lambda}=\prod\limits_{i=1}^{\ell(\lambda)}a_i\prod\limits_{j=1}^{k-1}(m_j(\lambda)!)$. If $u_1=0$, then $N_{f,k-1}(\mathbb{F}_r)=0$. If $u_1\neq 0$, then we have 
$$N_{f,k-1}(\mathbb{F}_r)
=\sum\limits_{\lambda\in \mathcal{P}_{k-1}}(-1)^{k-1-\ell(\lambda)}\frac{1}{P_{\lambda}}|X_{{\lambda}}|.$$   
\label{th Nf to X}
\end{theorem}
\begin{proof}
Recall that $N_{f,k-1}(\mathbb{F}_r)=|\{E\subseteq \mathbb{F}_r: |E|=k-1 ~\text{and} ~f(E)=0\}|$, where $f(E)=\delta\eta(\sigma_2(E)-\sigma_1(E)^2)+\sigma_1(E)-\delta$.
Without loss of generality, we can assume  $E=\{\alpha_1,\alpha_2,\dots,\alpha_{k-1}\}$. Since $\delta^{-1}=u_1+u_2\eta$, we have
$$\delta^{-1}f(E)=u_1\sigma_1(E)-1+\eta\left(\sigma_2(E)-\sigma_1(E)^2+u_2\sigma_1(E)\right).$$
Hence, $f(E)=0$ is equivalent to
$u_1\sigma_1(E)=1~\text{and}~\sigma_2(E)-\sigma_1(E)^2+u_2\sigma_1(E)=0.$
If $u_1=0$, then we obtain $N_{f,k-1}(\mathbb{F}_r)=0$. If $u_1\neq0$, then by
 $\sigma_1(E)^2=\sum\limits_{i=1}^{k-1}\alpha_i^2+2\sigma_2(E)$, we have $f(E)=0$ is equivalent to
$\sum\limits_{i=1}^{k-1}\alpha_i=\frac{1}{u_1}~\text{and}~\sum\limits_{i=1}^{k-1}\alpha_i^2=\frac{2u_1u_2-1}{u_1^2}.$ For any $1\leq i\leq k-1$, let $x_i=u_1\alpha_i$, and then $f(E)=0$ is equivalent to
$$\sum\limits_{i=1}^{k-1}x_i=1~\text{and}~\sum\limits_{i=1}^{k-1}x_i^2=B.$$
By the definition of $\overline{X}$, we obtain
$N_{f,k-1}(\mathbb{F}_r)=\frac{|\overline{X}|}{(k-1)!}$.
Since ${X}$ is symmetric, it follows from
 the Li--Wan distinct coordinate sieve (Lemma \ref{lemma WanDQ}) that
$$N_{f,k-1}(\mathbb{F}_r)=\frac{|\overline{X}|}{(k-1)!}= \sum\limits_{\lambda\in \mathcal{P}_{k-1}}(-1)^{k-1-\ell(\lambda)}\frac{1}{P_{\lambda}}|X_{{\lambda}}|. $$ 
\end{proof}
\vspace{-4mm}
\begin{remark}
By the proof of Theorem \ref{th Nf to X}, if $u_1=0$, then $N_f(\mathbb{F}_r)=0$, which implies that  $\mathrm{TGRL}_{k,k-2}(\mathbb{F}_r,\boldsymbol{1},\delta,\eta)$ is an MDS code. Thus, it suffices to assume $u_1\neq 0$ in this subsection.
\end{remark}
In order to determine $|X_{{\lambda}}|$, we first establish the following two lemmas.
\begin{lemma}\label{lemma fercixing}
Let $q=r^2$, where $r=p^m$ and $p$ is an odd prime. For $\mathbf{x}=(x_1,x_2,\dots,x_n)\in\mathbb{F}_r^n$, consider the quadratic form 	 $f(\mathbf{x})=\sum\limits_{i=1}^na_ix_i^2+(\sum\limits_{i=1}^na_ix_i)^2=\mathbf{x}M_f\mathbf{x}^{T}$, where $a_1,\dots,a_n\in\mathbb{F}_r$ and $M_f$ is the associated symmetric matrix. If $\det(M_f)\neq 0$, then for any $b\in\mathbb{F}_r^{*}$ and $\mathbf{c}\in\mathbb{F}_r^n$,
$$\sum\limits_{\mathbf{x}\in\mathbb{F}_r^n}\psi_1(bf(\mathbf{x})+\mathbf{c}\mathbf{x}^{T})=\chi(b)^n\chi(\det(M_f))G^n\psi_1(-\frac{\mathbf{c}M_f^{-1}\mathbf{c}^{T}}{4b}),$$
where $G=G(\chi,\psi_1)$ is the Gauss sum associated with the quadratic character $\chi$ and canonical additive character $\psi_1$ of $\mathbb{F}_r$. 
\end{lemma}
\begin{proof}
Let $f(x_1,x_2,\dots,x_n)=\sum\limits_{i=1}^na_ix_i^2+(\sum\limits_{i=1}^na_ix_i)^2=\mathbf{x}M_f\mathbf{x}^{T}$. Since $\det(M_f)\neq 0$,  there exists an invertible matrix $P$ over $\mathbb{F}_r$ such that $P^{T}M_{f}P=\operatorname{diag}(\lambda_1,\lambda_2,\dots,\lambda_n)$, where $\lambda_1,\lambda_2,\dots,\lambda_n\in\mathbb{F}_r^{*}$.
Let $(x_1,x_2,\dots,x_n)^{T}=P(z_1,z_2,\dots,z_n)^{T}$, then we have 	
\begin{equation}
\begin{aligned}
\sum\limits_{(x_1,\dots,x_n)\in\mathbb{F}_r^n}\psi_1(bf(x_1,\dots,x_n)) =\sum\limits_{(z_1,\dots,z_n)\in\mathbb{F}_r^n}\psi_1(b\sum\limits_{i=1}^n \lambda_iz_i^2)  
=\sum\limits_{(z_1,\dots,z_n)\in\mathbb{F}_r^n}\prod\limits_{i=1}^n\psi_1(b\lambda_iz_i^2)
&=\prod\limits_{i=1}^n(\sum\limits_{z_i\in\mathbb{F}_r}\psi_1(b\lambda_iz_i^2)).
\end{aligned}  
\label{eq sum prod1}	
\end{equation}
Note that for any $m\in\mathbb{F}_r$, the equation $z^2=m$ has exactly $1+\chi(m)$ solutions in $\mathbb{F}_r$.
Thus, for $1\leq i\leq n$,
\begin{equation}
\begin{aligned}
\sum\limits_{z_i\in\mathbb{F}_r}\psi_1(b\lambda_iz_i^2)=\sum\limits_{m\in\mathbb{F}_r}(1+\chi(m))\psi_1(b\lambda_i m)  
=\sum\limits_{m\in\mathbb{F}_r}\chi(m)\psi_1(b\lambda_i m)
=\sum\limits_{u\in\mathbb{F}_r}\chi((b\lambda_i)^{-1}u)\psi_1(u)
=\chi(b\lambda_i)G,
\end{aligned}   
\label{eq sumG1}
\end{equation}
where the second equality follows from the orthogonality of additive characters.
Combined with Eqs. \eqref{eq sum prod1}	and \eqref{eq sumG1}, we deduce that
\begin{equation}
\begin{aligned}
\sum\limits_{(x_1,\dots,x_n)\in\mathbb{F}_q^n}\psi_1(bf(x_1,\dots,x_n)) 
&=\prod\limits_{i=1}^n(\chi(b\lambda_i)G)
=\chi(b)^{n}\chi(\lambda_1\lambda_2\cdots\lambda_n)G^{n}
=\chi(b)^{n}\chi(\det(M_f))G^{n}.
\end{aligned}   
\label{eq delta p}
\end{equation}  
Let $\mathbf{y}=\mathbf{x}+\frac{1}{2b}\mathbf{c}M_f^{-1}$, and then we have $bf(\mathbf{x})+\mathbf{c}\mathbf{x}^{T}=bf(\mathbf{y}-\frac{\mathbf{c}M_f^{-1}\mathbf{c}^{T}}{4b})$.  By Eq. \eqref{eq delta p}, we obtain  
$$\sum\limits_{\mathbf{x}\in\mathbb{F}_r^n}\psi_1(bf(\mathbf{x})+\mathbf{c}\mathbf{x}^{T})
=\psi_1(-\frac{\mathbf{c}M_f^{-1}\mathbf{c}^{T}}{4b})\sum\limits_{\mathbf{y}\in\mathbb{F}_r^n}\psi_1(bf(\mathbf{y}))
=\chi(b)^n\chi(\det(M_f))G^n\psi_1(-\frac{\mathbf{c}M_f^{-1}\mathbf{c}^{T}}{4b}).$$
\end{proof}
\vspace{-9mm}
\begin{lemma}\label{lemma zhishuhe}
Let $q=r^2$, where $r=p^m$ and $p$ is an odd prime. For any $\lambda=(a_1,a_2,\dots,a_s)\in \mathcal{P}_{k-1}$, define 
$$Q_{\lambda}(x_1,\dots,x_s)=\sum\limits_{j=1}^sa_jx_j^2~\text{and}~ L_{\lambda}(x_1,\dots,x_s)=\sum\limits_{j=1}^sa_jx_j.$$
Let $J_{\lambda}=\{1\leq j\leq s: p\nmid a_j\}$ and $\Delta_{J_{\lambda}}=\prod\limits_{j\in J_{\lambda}}a_j$ with $\Delta_{\emptyset}=1$. 
Then for any $b\in\mathbb{F}_r^{*}$ and $z\in\mathbb{F}_r$, we have
$$\sum\limits_{\mathbf{x}\in\mathbb{F}_r^s}\psi_1(bQ_{\lambda}(\mathbf{x})+zL_{\lambda}(\mathbf x ))=q^{s-|J_{\lambda}|}\chi(b)^{|J_{\lambda}|}\chi(\Delta_{J_{\lambda}})G^{|J_{\lambda}|}\psi_1(-\frac{(k-1)z^2)}{4b}),$$ 
where $G=G(\chi,\psi_1)$ is the Gauss sum associated with the quadratic character $\chi$ and the canonical additive character $\psi_1$ of $\mathbb{F}_r$.
\end{lemma}
\begin{proof}    
For any $\lambda=(a_1,a_2,\dots,a_s)\in \mathcal{P}_{k-1}$, we have $\sum\limits_{j=1}^sa_j=k-1$, which implies that $\sum\limits_{j\in J_{\lambda}}a_j=k-1.$
If $J_{\lambda}=\emptyset$, then we obtain $Q_{\lambda}=L_{\lambda}=0$,  $\Delta_{J_{\lambda}}=1$ and $p\mid (k-1)$. Since $\psi_1(0)=1$, we have
$\sum\limits_{\mathbf{x}\in\mathbb{F}_r^s}\psi_1(bQ_{\lambda}(\mathbf{x})+zL_{\lambda}(\mathbf{x}))=\sum\limits_{\mathbf{x}\in\mathbb{F}_r^s}\psi_1(0)=r^s$. Moreover, $|J_{\lambda}|=0$ and $\chi(\Delta_{J_{\lambda}})=1$, which yields equality of the two sides.

Now suppose $J_{\lambda}=\{i_1,i_2,\dots,i_t\}$ with $t\geq 1$. Let $\mathbf{x}_{J_{\lambda}}=(x_{i_1},x_{i_2},\dots,x_{i_t})$, $\mathbf{a}_{J_{\lambda}}=(a_{i_1},a_{i_2},\dots,a_{i_t})$ and $A_{J_{\lambda}}=\operatorname{diag}(a_{i_1},a_{i_2},\dots,a_{i_t})$. Then $Q_{\lambda}(x_1,x_2,\dots,x_s)=\sum\limits_{j\in J_{\lambda}}a_jx_j^2=\mathbf{x}_{J_{\lambda}}A_{J_{\lambda}}\mathbf{x}_{J_{\lambda}}^{T}$ and
$L_{\lambda}(x_1,x_2,\dots,x_s)=\sum\limits_{j\in J_{\lambda}}a_jx_j=\mathbf{a}_{J_{\lambda}}\mathbf{x}_{J_{\lambda}}^{T}.$
Since $p\nmid\Delta_{J_{\lambda}}$, we obtain that $A_{J_{\lambda}}$ is invertible and $\det A_{J_{\lambda}}=\Delta_{J_{\lambda}}\neq0$. Moreover, noting that $\mathbf{a}_{J_{\lambda}}A_{J_{\lambda}}^{-1}=(1,1,\dots,1)$, we have $\mathbf{a}_{J_{\lambda}}A_{J_{\lambda}}^{-1}\mathbf{a}_{J_{\lambda}}^{T}
=\sum\limits_{j\in J_{\lambda}}a_j=k-1.$
Hence, 
\begin{equation}
	\begin{aligned}
		&\sum\limits_{(x_1,\dots,x_s)\in\mathbb{F}_r^s}\psi_1\big(bQ_{\lambda}(x_1,\dots,x_s)+zL_{\lambda}(x_1,\dots,x_s)\big)\\
		&=\sum\limits_{(x_1,\dots,x_s)\in\mathbb{F}_r^s}\psi_1\left(b\sum\limits_{j\in J_{\lambda}}a_jx_j^2+z\sum\limits_{j\in J_{\lambda}}a_jx_j\right)\\
		&=r^{s-t}\sum\limits_{(x_{i_1},x_{i_2},\dots,x_{i_t})\in\mathbb{F}_r^{t}}
		\psi_1\left(b\mathbf{x}_{J_{\lambda}}A_{J_{\lambda}}\mathbf{x}_{J_{\lambda}}^{T}+z\mathbf{a}_{J_{\lambda}}\mathbf{x}_{J_{\lambda}}^{T}\right)\\
		&=r^{s-t}\chi(b)^t\chi(\Delta_{J_{\lambda}})G^t\psi_1\left(-\frac{(k-1)z^2}{4b}\right),
	\end{aligned}
\end{equation}
where the last equality is follows from Lemma \ref{lemma fercixing}.
\end{proof}
\vspace{-1.5mm}
Based on  Lemma \ref{lemma zhishuhe}, we obtain the following theorem, which gives the size of $X_{\lambda}$.
\begin{theorem}\label{th XDtau}
Let $q=r^2$, where $r=p^m$ and $p$ is an odd prime.
For any $\lambda=(a_1,a_2,\dots,a_s)\in \mathcal{P}_{k-1}$, define $J_{\lambda}=\{1\leq j\leq s: p\nmid a_j\}$ and $\Delta_{J_{\lambda}}=\prod\limits_{j\in J_{\lambda}}a_j$ with $\Delta_{\emptyset}=1$. Let $D=k-2(k-1)u_1u_2$ and $\chi$ be the quadratic character of $\mathbb{F}_r$.
\begin{enumerate}
	\item  If $p\nmid(k-1)$, then we have
	$$|X_{\lambda}|=
	\begin{cases}
		r^{s-2}+\chi(D)\chi\left((-1)^{\frac{|J_{\lambda}|}{2}}\Delta_{J_{\lambda}}\right)r^{s-1-\frac{|J_{\lambda}|}{2}}, &\text{if}~ |J_{\lambda}| ~\text{is even},\\[2mm]
		r^{s-2}+\nu(D)\chi\left((-1)^{\frac{|J_{\lambda}|-1}{2}}(k-1)\Delta_{J_{\lambda}}\right)r^{s-\frac{|J_{\lambda}|+3}{2}}, &\text{if}~ |J_{\lambda}| ~\text{is odd},
	\end{cases}$$
	where $\nu(D)=r-1$ if $D=0$ and $\nu(D)=-1$ if $D\neq 0$.
	\item If $p\mid(k-1)$, then we have
	$$|X_{\lambda}|=
	\begin{cases}
		r^{s-2}, &\text{if}~ J_{\lambda}\neq\emptyset,\\
		0, &\text{if}~ J_{\lambda}=\emptyset.
	\end{cases}$$
	\label{th X}	
\end{enumerate}

\end{theorem}
\begin{proof}
For a fixed $\lambda=(a_1,a_2,\dots,a_s)\in \mathcal{P}_{k-1}$, we  arbitrarily choose $\tau_{\lambda}=(i_1i_2\cdots i_{a_1})(j_1j_2\cdots j_{a_2})\cdots\allowbreak(l_1l_2\cdots l_{a_s})\allowbreak\in S_{k-1}$.
For any $(x_1,x_2,\dots,x_{k-1})\in X_{\tau_{\lambda}}$, let
$x_{i_1}=\cdots =x_{i_{a_1}}=c_1,\dots,x_{l_1}=\cdots= x_{l_{a_s}}=c_s,$
where $c_1,c_2,\dots,c_s\in\mathbb{F}_r$. Define $Q_{\lambda}(x_1,\dots,x_s)=\sum\limits_{j=1}^sa_jx_j^2$ and $L_{\lambda}(x_1,\dots,x_s)=\sum\limits_{j=1}^sa_jx_j$, then we obtain
$$\sum\limits_{i=1}^{k-1}x_i^2=\sum\limits_{j=1}^sa_jc_j^2=Q_{\lambda}(c_1,\dots,c_s)~\text{and}~
\sum\limits_{i=1}^{k-1}x_i=\sum\limits_{j=1}^sa_jc_j=L_{\lambda}(c_1,\dots,c_s),$$
which implies that
\begin{equation}
|X_{{\lambda}}|\triangleq |X_{\tau_{\lambda}}|=|\{(c_1,c_2,\dots,c_s)\in\mathbb{F}_r^s:L_{\lambda}(c_1,\dots,c_s)=1,~Q_{\lambda}(c_1,\dots,c_s)=B\}.
\label{eq Xlambda}
\end{equation}
If $J_{\lambda}=\emptyset$, then we obtain $L_{\lambda}=0$, which implies that $|X_{\lambda}|=0$. 
If $J_{\lambda}\neq \emptyset$, let $\psi_b$ and $\psi_z$ be the additive character of $\mathbb{F}_r$, where $b,z\in\mathbb{F}_r$. 
By the orthogonality of additive characters, we have
\begin{equation}\label{eq:fr-orthogonality}
	\begin{aligned}
		|X_{\lambda}|&=|\{\mathbf{x}\in\mathbb{F}_r^s:Q_{\lambda}(\mathbf{x})=B,~L_{\lambda}(\mathbf{x})=1\}|\\
		&=\sum\limits_{\substack{\mathbf{x}\in\mathbb{F}_r^s, Q_{\lambda}(\mathbf{x})=B,~L_{\lambda}(\mathbf{x})=1}}1\\
		&=\sum\limits_{\mathbf{x}\in\mathbb{F}_r^s}\frac{1}{r^2}\sum\limits_{b,z\in\mathbb{F}_r}
		\psi_b(Q_{\lambda}(\mathbf{x}))\overline{\psi_b(B)}
		\psi_z(L_{\lambda}(\mathbf{x}))\overline{\psi_z(1)}\\
		&=\frac{1}{r^2}\sum\limits_{z\in\mathbb{F}_r}\psi_1(-z)\sum\limits_{\mathbf{x}\in\mathbb{F}_r^s}\psi_1(zL_{\lambda}(\mathbf{x}))+\frac{1}{r^2}\sum\limits_{b\in\mathbb{F}_r^{*}}\sum\limits_{z\in\mathbb{F}_r}\psi_1(-bB-z)\sum\limits_{\mathbf{x}\in\mathbb{F}_r^s}\psi_1(bQ_{\lambda}(\mathbf{x})+zL_{\lambda}(\mathbf{x}))\\
		&=r^{s-2}+\frac{1}{r^2}\sum\limits_{b\in\mathbb{F}_r^{*}}\sum\limits_{z\in\mathbb{F}_r}
		\psi_1(-bB-z)\sum\limits_{\mathbf{x}\in\mathbb{F}_r^s}
		\psi_1(bQ_{\lambda}(\mathbf{x})+zL_{\lambda}(\mathbf{x})),
	\end{aligned}
\end{equation}
where the last equality follows from the fact that $J_{\lambda}\neq 0$ and $\sum\limits_{\mathbf{x}\in\mathbb{F}_r^s}\psi_1(zL_{\lambda}(\mathbf{x}))=0$ for any $z\in\mathbb{F}_r^{*}$.
By Lemma \ref{lemma zhishuhe}, we obtain
\begin{align*}
	|X_{\lambda}|=r^{s-2}+r^{s-|J_{\lambda}|-2}\chi(\Delta_{J_{\lambda}})G^{|J_{\lambda}|}
	\sum\limits_{b\in\mathbb{F}_r^{*}}\psi_1(-bB)\chi(b)^{|J_{\lambda}|}
	\sum\limits_{z\in\mathbb{F}_r}\psi_1\left(-\frac{(k-1)z^2}{4b}-z\right).
\end{align*}
If $p\mid(k-1)$, then $\sum\limits_{z\in\mathbb{F}_r}\psi_1(-\frac{(k-1)z^2}{4b}-z)=\sum\limits_{z\in\mathbb{F}_r}\psi_1(-z)=0$, which implies that $|X_{\lambda}|=r^{s-2}$. 

Now suppose $p\nmid(k-1)$, then we have $J_{\lambda}\neq \emptyset$. Note that
$-\frac{(k-1)z^2}{4b}-z
=-\frac{k-1}{4b}\left(z+\frac{2b}{k-1}\right)^2+\frac{b}{k-1}$, by Lemma \ref{lemma fercixing}, we have
$\sum\limits_{z\in\mathbb{F}_r}\psi_1(-\frac{(k-1)z^2}{4b}-z)
=\chi(-\frac{k-1}{4b})G\psi_1(\frac{b}{k-1})
=\chi(-(k-1))\chi(b)G\psi_1(\frac{b}{k-1}).$
Thus,
\begin{align*}
	|X_{\lambda}|=r^{s-2}+r^{s-|J_{\lambda}|-2}
	\chi(-(k-1)\Delta_{J_{\lambda}})G^{|J_{\lambda}|+1}
	\sum\limits_{b\in\mathbb{F}_r^{*}}\psi_1\left(\frac{bD}{k-1}\right)\chi(b)^{|J_{\lambda}|+1}.
\end{align*}
When $|J_{\lambda}|$ is even, we have $\chi(b)^{|J_{\lambda}|+1}=\chi(b)$. If $D=0$, then
$x\sum\limits_{b\in\mathbb{F}_r^{*}}\psi_1(\frac{bD}{k-1})\chi(b)^{|J_{\lambda}|+1}
=\sum\limits_{b\in\mathbb{F}_r^{*}}\psi_1(0)\chi(b)=0,$ 
which implies that $|X_{\lambda}|=r^{s-2}$. If $D\neq0$, then
$\sum\limits_{b\in\mathbb{F}_r^{*}}\psi_1(\frac{bD}{k-1})\chi(b)^{|J_{\lambda}|+1}
=\chi(\frac{D}{k-1})G.$
By Lemma \ref{lemma G2}, we obtain
\begin{align*}
	|X_{\lambda}|&=r^{s-2}+r^{s-|J_{\lambda}|-2}\chi(-D\Delta_{J_{\lambda}})G^{|J_{\lambda}|+2}
	=r^{s-2}+\chi(D)\chi\left((-1)^{\frac{|J_{\lambda}|}{2}}\Delta_{J_{\lambda}}\right)r^{s-1-\frac{|J_{\lambda}|}{2}}.
\end{align*}
When $|J_{\lambda}|$ is odd, we have $\chi(b)^{|J_{\lambda}|+1}=1$. By Lemma \ref{lemma G2}, we have
$$|X_{\lambda}|=r^{s-2}+\chi\left((-1)^{\frac{|J_{\lambda}|-1}{2}}(k-1)\Delta_{J_{\lambda}}\right)r^{s-\frac{|J_{\lambda}|+3}{2}}
   \sum\limits_{b\in\mathbb{F}_r^{*}}\psi_1(\frac{bD}{k-1}  ).$$
If $D\neq0$, then $\sum\limits_{b\in\mathbb{F}_r^{*}}\psi_1(\frac{bD}{k-1})=-1$, implying
$|X_{\lambda}|=r^{s-2}-\chi((-1)^{\frac{|J_{\lambda}|-1}{2}}(k-1)\Delta_{J_{\lambda}})r^{s-\frac{|J_{\lambda}|+3}{2}}.$
If $D=0$, then $\sum\limits_{b\in\mathbb{F}_r^{*}}\psi_1(\frac{bD}{k-1})=r-1$, implying
$|X_{\lambda}|=r^{s-2}+(r-1)\chi((-1)^{\frac{|J_{\lambda}|-1}{2}}(k-1)\Delta_{J_{\lambda}})r^{s-\frac{|J_{\lambda}|+3}{2}}.$ Based on the above discussion, the proof is complete.
\end{proof}
In the following theorem, we determine the weight distribution of the NMDS TGRL code $\mathrm{TGRL}_{k,k-2}(\mathbb{F}_r,\boldsymbol{1},\delta,\eta)$.
\begin{theorem}\label{th weight distribution sum}
Suppose that $q=r^2$, where $r=p^m$ and $p$ is an odd prime. Let $\mathrm{TGRL}_{k,k-2}(\mathbb{F}_r,\boldsymbol{1},\delta,\eta)$ be an $[r+2,k,r+2-k]$ NMDS code over $\mathbb{F}_q$, where $3\leq k\leq r-3$, $\delta\in\mathbb{F}_q^{*}$ and $\eta\in\mathbb{F}_q\setminus\mathbb{F}_r$. 
For any $\lambda=(a_1,a_2,\dots,a_s)\in \mathcal{P}_{k-1}$, define $P_{\lambda}=\prod\limits_{i=1}^{\ell(\lambda)}a_i\prod\limits_{j=1}^{k-1}(m_j(\lambda)!)$, $J_{\lambda}=\{1\leq j\leq s: p\nmid a_j\}$ and $\Delta_{J_{\lambda}}=\prod\limits_{j\in J_{\lambda}}a_j$ with $\Delta_{\emptyset}=1$. Let $\chi$ be the quadratic character of $\mathbb{F}_r$,
$$U_{k-1}=\sum\limits_{\substack{\lambda\in\mathcal{P}_{k-1}, |J_{\lambda}|~\text{even}}}\frac{(-1)^{k-1-\ell(\lambda)}}{P_{\lambda}}\chi((-1)^{\frac{|J_{\lambda}|}{2}}\Delta_{J_{\lambda}})r^{\ell(\lambda)-\frac{|J_{\lambda}|}{2}}$$
and
$$V_{k-1}=\sum\limits_{\substack{\lambda\in\mathcal{P}_{k-1}, |J_{\lambda}|~\text{odd}}}\frac{(-1)^{k-1-\ell(\lambda)}}{P_{\lambda}}\chi((-1)^{\frac{(|J_{\lambda}|-1)}{2}}\Delta_{J_{\lambda}})r^{\ell(\lambda)-\frac{(|J_{\lambda}|+1)}{2}}.$$
\begin{enumerate}
	\item If $p\nmid(k-1)$ and $D=k-2(k-1)u_1u_2\neq0$, then
	$$A_{r+2-k}=\frac{(q-1)}{r^2}\binom{r}{k-1}+\frac{(q-1)\chi(D)}{r}U_{k-1}-\frac{(q-1)\chi(k-1)}{r}V_{k-1}.$$
	\item If $p\nmid(k-1)$ and $D=k-2(k-1)u_1u_2=0$, then
	$$A_{r+2-k}=\frac{(q-1)}{r^2}\binom{r}{k-1}+\frac{(q-1)(r-1)\chi(k-1)}{r}V_{k-1}.$$
	\item If $p\mid(k-1)$, then
	$$A_{r+2-k}=\frac{(q-1)}{r^2}\left(\binom{r}{k-1}-\binom{r/p}{(k-1)/p}\right).$$
\end{enumerate}
Thus, the weight distributions of $\mathrm{TGRL}_{k,k-2}(\mathbb{F}_r,\boldsymbol{1},\delta,\eta)$ and $\mathrm{TGRL}_{k,k-2}(\mathbb{F}_r,\boldsymbol{1},\delta,\eta)^{\perp}$ are determined by Lemma \ref{lemma hengdengshi}.	
\end{theorem}
\begin{proof}
By Theorem \ref{lemma zhongyaoyinli}, we have $A_{r+2-k}=(q-1)N_{f,k-1}(\mathbb{F}_r)$.
For any $\lambda=(a_1,a_2,\dots,a_s)\in \mathcal{P}_{k-1}$ and  $P_{\lambda}=\prod\limits_{i=1}^{\ell(\lambda)}a_i\prod\limits_{j=1}^{k-1}(m_j(\lambda)!)$, it follows from Lemma  \ref{lemma Stirling sum} that
\begin{equation}\label{eq:fr-cycle}
	\begin{aligned}
		\sum\limits_{\lambda\in \mathcal{P}_{k-1}}(-1)^{k-1-\ell(\lambda)}\frac{1}{P_{\lambda}}r^{\ell(\lambda)-2}
		=\frac{1}{(k-1)!}\sum\limits_{s=1}^{k-1}(-1)^{k-1-s}r^{s-2}c(k-1,s)
		=\frac{1}{r^2}\binom{r}{k-1}.
	\end{aligned}
\end{equation}
When $p\nmid(k-1)$, by Theorems \ref{th Nf to X} and \ref{th XDtau}, together with Eq. \eqref{eq:fr-cycle}, 
$$
N_{f,k-1}(\mathbb F_r)=\frac{1}{r^2}\binom{r}{k-1}
+\frac{\chi(D)}r U_{k-1}+\frac{\nu(D)\chi(k-1)}r V_{k-1}.
$$
If $D=0$, then we have $\chi(D)=0$ and $\nu(D)=r-1$. Thus,
$N_{f,k-1}(\mathbb{F}_r)=\frac{1}{r^2}\binom{r}{k-1}+\frac{(r-1)\chi(k-1)}{r}V_{k-1},$
which implies that
$$A_{r+2-k}=\frac{(q-1)}{r^2}\binom{r}{k-1}+\frac{(q-1)(r-1)\chi(k-1)}{r}V_{k-1}.$$
If $D\neq0$, then we have $\nu(D)=-1$. Thus,
$N_{f,k-1}(\mathbb{F}_r)=\frac{1}{r^2}\binom{r}{k-1}+\frac{\chi(D)}{r}U_{k-1}-\frac{\chi(k-1)}{r}V_{k-1},$
which implies that
$$A_{r+2-k}=\frac{(q-1)}{r^2}\binom{r}{k-1}+\frac{(q-1)\chi(D)}{r}U_{k-1}-\frac{(q-1)\chi(k-1)}{r}V_{k-1}.$$
Now suppose that $p\mid(k-1)$. By Theorems \ref{th Nf to X} and \ref{th XDtau}, together with Eq. \eqref{eq:fr-cycle}, we have
\begin{align*}
	N_{f,k-1}(\mathbb{F}_r)
	=\sum\limits_{\substack{\lambda\in\mathcal{P}_{k-1},J_{\lambda}\neq\emptyset}}(-1)^{k-1-\ell(\lambda)}\frac{1}{P_{\lambda}}r^{\ell(\lambda)-2}
	=\frac{1}{r^2}\binom{r}{k-1}
	-\sum\limits_{\substack{\lambda\in\mathcal{P}_{k-1},J_{\lambda}=\emptyset}}(-1)^{k-1-\ell(\lambda)}\frac{1}{P_{\lambda}}r^{\ell(\lambda)-2}.
\end{align*}
 For any $\lambda=(a_1,a_2,\dots,a_s)\in\mathcal{P}_{k-1}$,  $J_{\lambda}=\emptyset$ if and only if $a_i$ is divisible by $p$ for any $1\leq i\leq s$. Thus, the map
 $$\lambda=(a_1,a_2,\dots,a_s)\longmapsto \mu=(\frac{a_1}{p},\frac{a_2}{p},\dots,\frac{a_s}{p})$$
 is a bijection from $\{\lambda\in\mathcal{P}_{k-1}: J_{\lambda}=\emptyset\}$ onto $\mathcal{P}_{\frac{k-1}{p}}$. Furthermore, we have $\ell(\lambda)=\ell(\mu)$ and $P_{\lambda}=p^{\ell(\mu)}P_{\mu}$. Since $p$ is odd, we obtain $(-1)^{k-1-\ell(\lambda)}=(-1)^{\frac{k-1}{p}-\ell(\mu)}$.
By Lemma  \ref{lemma Stirling sum},                  
\begin{align*}
	\sum\limits_{\substack{\lambda\in\mathcal{P}_{k-1}, J_{\lambda}=\emptyset}}(-1)^{k-1-\ell(\lambda)}\frac{1}{P_{\lambda}}r^{\ell(\lambda)-2}
	=\frac{1}{r^2}\sum\limits_{\mu\in\mathcal{P}_{\frac{k-1}{p}}}(-1)^{\frac{k-1}{p}-\ell(\mu)}
	\frac{1}{P_{\mu}}\left(\frac{r}{p}\right)^{\ell(\mu)}
	=\frac{1}{r^2}\binom{r/p}{(k-1)/p},
\end{align*}     
which implies that
$N_{f,k-1}(\mathbb{F}_r)=\frac{1}{r^2}\left(\binom{r}{k-1}-\binom{r/p}{(k-1)/p}\right)$.
Thus,
$$A_{r+2-k}=\frac{(q-1)}{r^2}\left(\binom{r}{k-1}-\binom{r/p}{(k-1)/p}\right),$$
and both the weight distribution of $\mathrm{TGRL}_{k,k-2}(\mathbb{F}_q,\boldsymbol{1},\delta,\eta)$ and that of its dual are determined by $A_{q+2-k}$ and Lemma \ref{lemma hengdengshi}.
\end{proof}
\begin{example}
Let $r=7$, $q=49$ and $k=4$. Choose $\eta\in\mathbb F_{49}$ such that $\eta^2=-1$ and let $\delta=(1+3\eta)^{-1}=5+6\eta$. Since $-1$ is a non-square element in $\mathbb F_7$, we have $\eta\in\mathbb F_{49}\setminus\mathbb F_7$. Then $u_1=1$, $u_2=3$ and
$B=2u_1u_2-1=5$ and $D=1-(k-1)B=0$
In this case, $f(E)=0$ is equivalent to $\sum\limits_{x\in E}x=1$ and $\sum\limits_{x\in E}x^2=5$ for any $E\subseteq\mathbb F_7$ with $|E|=3$. The set $\{0,2,6\}$ satisfies both equalities. Thus $C=\mathrm{TGRL}_{4,2}(\mathbb F_7,\boldsymbol 1,\delta,\eta)$ is a $[9,4,5]$ NMDS code over $\mathbb F_{49}$.

For any $\lambda\in\mathcal P_3$, the parameters in Theorem \ref{th weight distribution sum} are given as follows:
$$
\begin{array}{c|ccccc|c}
	\lambda &\ell(\lambda)&P_\lambda&|J_\lambda|&\Delta_{J_\lambda}&|X_\lambda|&
	(-1)^{3-\ell(\lambda)}|X_\lambda|/P_\lambda\\ \hline
	(3) &1&3&1&3&1&1/3\\
	(2,1)&2&2&2&2&1&-1/2\\
	(1,1,1)&3&6&3&1&13&13/6
\end{array}
$$
Since $\chi(3)=\chi(-1)=-1$, we have
$$
V_3=\frac{\chi(3)}{3}+\frac{7\chi(-1)}{6}=-\frac32 .
$$
By 2) of Theorem~\ref{th weight distribution sum}, we obtain
$$
A_5=A_4^\perp=48\left(\frac{1}{49}\binom{7}{3}
+\frac{6\chi(3)}7V_3\right)
=48\left(\frac57+\frac97\right)=96.
$$
By the weight distribution identity for NMDS codes, $A_6=\binom96(49-1)-4A_5=3648$ and $A^\perp_5=\binom95(49-1)-5A_4^\perp=5568$. Similarly, we obtain
\begin{align*}
	W_C(z)&=1+96z^5+3648z^6+74880z^7+897744z^8+4788432z^9,\\
	W_{C^\perp}(z)&=1+96z^4+5568z^5+178368z^6+3665856z^7
	+43993632z^8+234631728z^9.
\end{align*}
\end{example}
\vspace{-4mm}
\subsection{Weight distribution for $\mathrm{TGRL}_{k,k-2}(\mathbb{F}_r^{*},\mathbf{1},\delta,\eta)$}
In this subsection, consider 
$A=\{\alpha_1,\alpha_2,\dots,\alpha_n\}=\mathbb{F}_r^{*}$ with  distinct elements $\alpha_1,\dots,\alpha_n$.  By Lemma \ref{lemma dengjia eta}, we can always assume that $\eta\in \mathbb{F}_q\backslash \mathbb{F}_r$, which implies that
$\{1,\eta\}$ is a basis of $\mathbb{F}_q$ over $\mathbb{F}_r$. As in the preceding subsection, let $\delta^{-1}=u_1+u_2\eta$, where $u_1,u_2\in\mathbb{F}_r$, and let $B=2u_1u_2-1$. For $0\leq h\leq k-1$, let
$$M_h=\left\{E\subseteq\mathbb F_r: |E|=h,
\sum_{x\in E}x=1,\sum_{x\in E}x^2=B\right\}$$ and
$$M_h^*=\left\{E\subseteq\mathbb F_r^{*}: |E|=h,
\sum_{x\in E}x=1,\sum_{x\in E}x^2=B\right\}.$$
With the notation above, the following theorem reduces the weight distribution of NMDS code  $\mathrm{TGRL}_{k,k-2}(\mathbb{F}_r^{*},\boldsymbol{1},\delta,\eta)$ to the size of $M_h$.
\begin{theorem}\label{th:frstar-nmds}
Suppose that $q=r^2$, where $r=p^m$ and $p$ is an odd prime. Let $\mathrm{TGRL}_{k,k-2}(\mathbb{F}_r^{*},\boldsymbol{1},\delta,\eta)$ be an $[r+1,k,r+1-k]$ NMDS code over $\mathbb{F}_q$, where $3\leq k\leq r-4$, $\delta\in\mathbb{F}_q^{*}$ and $\eta\in\mathbb{F}_q\setminus\mathbb{F}_r$. Then
	\begin{equation}\label{eq:star-main}
		A_{r+1-k}
		=(q-1)\sum_{h=1}^{k-1}(-1)^{k-1-h}|M_h|.
	\end{equation}
\end{theorem}
\begin{proof}
	Recall that $N_{f,k-1}(\mathbb{F}_r^{*})=|\{E\subseteq \mathbb{F}_r^{*}: |E|=k-1 ~\text{and} ~f(E)=0\}|$, where $f(E)=\delta\eta(\sigma_2(E)-\sigma_1(E)^2)+\sigma_1(E)-\delta$. Since $\delta^{-1}f(E)=u_1\sigma_1(E)-1+
	\eta\left(\sigma_2(E)-\sigma_1(E)^2+u_2\sigma_1(E)\right)$, similar to the proof of Theorem \ref{th Nf to X}, we have $f(E)=0$ if and only if
	\begin{equation}
		\sum_{\alpha\in E}u_1\alpha=1\quad\text{and}\quad
		\sum_{\alpha\in E}(u_1\alpha)^2=B.
		\label{fE=0cytj}
	\end{equation}
	Since $\mathrm{TGRL}_{k,k-2}(\mathbb F_r^*,\mathbf 1,\delta,\eta)$ is an NMDS code, we have $N_{f,k-1}(\mathbb{F}_r^{*})>0$, which implies that
	$u_1\neq 0$. For any $E\subseteq \mathbb{F}_r^{*}$, let $E^{\prime}=u_1E=\{u_1\alpha:\alpha\in E\}$. Then we have
\begin{equation*}
\begin{aligned}
N_{f,k-1}(\mathbb F_r^*)
&=|\{E^{\prime}\subseteq \mathbb{F}_r^{*}: |E^{\prime}|=k-1,  \sum\limits_{x\in E^{\prime}}x=1,
\sum\limits_{x\in E^{\prime}}x^2=B\}|
=|M_{k-1}^{*}|.
\end{aligned}
\end{equation*}	
For any $1\leq h\leq k-1$,
Since 
\begin{equation}
\begin{aligned}
M_h&=\{E\subseteq\mathbb F_r: |E|=h,
\sum\limits_{x\in E}x=1,\sum\limits_{x\in E}x^2=B\}\\
&=\{E\subseteq\mathbb F_r^{*}: |E|=h,
\sum\limits_{x\in E}x=1,\sum\limits_{x\in E}x^2=B\}\bigcup\{E\subseteq\mathbb F_r: 0\in E, |E|=h,
\sum\limits_{x\in E}x=1,\sum\limits_{x\in E}x^2=B\}\\
&=M_h^{*}\cup M_{h-1},
\end{aligned}
\end{equation}
we have $M_h=M_h^*+M_{h-1}^*.$ Noting that $M_0^*=0$, we obtain
\begin{align*}
	N_{f,k-1}(\mathbb F_r^*)=M_{k-1}^*
	&=M_{k-1}-M_{k-2}^*
	=\cdots=\sum_{h=1}^{k-1}(-1)^{k-1-h}M_h.
\end{align*}
Consequently, we obtain
$A_{r+1-k}
=(q-1)N_{f,k-1}(\mathbb F_r^*)
=(q-1)\sum\limits_{h=1}^{k-1}(-1)^{k-1-h}M_h$ by Theorem \ref{lemma zhongyaoyinli}.
\end{proof}
\vspace{-4mm}
Next, we determine $|M_h|$
based on the results of the previous subsection. 
For any $1\leq h\leq k-1$, let $D_h=1-hB$,
$$X=\left\{(x_1,\ldots,x_h)\in\mathbb F_r^h:
\sum_{i=1}^h x_i=1,\ \sum_{i=1}^h x_i^2=B\right\}$$
and let $\overline{X}$ is the subset of $X$ with pairwise distinct coordinates, i.e. 
$$\overline{X}=\left\{(x_1,\ldots,x_h)\in\mathbb F_r^h:
\sum_{i=1}^h x_i=1,\ \sum_{i=1}^h x_i^2=B,\ x_i\neq x_j~\text{for any} ~i\neq j\right\}.$$
Clearly, from the above definition, we obtain
$M_h=\frac{|\overline{X}|}{h!}$.
\begin{theorem}\label{th:frstar-count}
Suppose that $q=r^2$, where $r=p^m$ and $p$ is an odd prime. For any $\lambda=(a_1,a_2,\dots,a_s)\in \mathcal{P}_{h}$, define $P_{\lambda}=\prod\limits_{i=1}^{s}a_i\prod\limits_{j=1}^{h}(m_j(\lambda)!)$, $J_{\lambda}=\{1\leq j\leq \ell(\lambda): p\nmid a_j\}$ and $\Delta_{J_{\lambda}}=\prod\limits_{j\in J_{\lambda}}a_j$ with $\Delta_{\emptyset}=1$.
Let  $\chi$ be the quadratic character of $\mathbb F_r$, 
$$U_{h}=\sum\limits_{\substack{\lambda\in\mathcal{P}_{h}\\ |J_{\lambda}|~\text{even}}}\frac{(-1)^{h-\ell(\lambda)}}{P_{\lambda}}\chi((-1)^{\frac{|J_{\lambda}|}{2}}\Delta_{J_{\lambda}})r^{\ell(\lambda)-\frac{|J_{\lambda}|}{2}}$$
and
$$V_{h}=\sum\limits_{\substack{\lambda\in\mathcal{P}_{h}\\ |J_{\lambda}|~\text{odd}}}\frac{(-1)^{h-\ell(\lambda)}}{P_{\lambda}}\chi((-1)^{\frac{(|J_{\lambda}|-1)}{2}}\Delta_{J_{\lambda}})r^{\ell(\lambda)-\frac{(|J_{\lambda}|+1)}{2}}.$$
For any  $1\leq h\leq k-1$, we have
\begin{equation}\label{eq:star-coeff}
M_h=
\begin{cases}
\displaystyle\frac{1}{r^2}\binom rh+
\frac{\chi(D_h)}r U_h+\frac{\nu(D_h)\chi(h)}r V_h,
&\text{if }p\nmid h,\\[6pt]
\displaystyle\frac{1}{r^2}\left(\binom rh-\binom{r/p}{h/p}\right),
&\text{if }p\mid h,
\end{cases}
\end{equation}
where $\nu(D_h)=r-1$ if $D_h=0$ and $\nu(D_h)=-1$ otherwise.
\end{theorem}
\begin{proof}
For $h=1$, Since $\mathcal{P}_1=\{(1)\}$, we have $U_1=0$ and $V_1=1$. Both sides of
Eq. \eqref{eq:star-coeff} are equal to $(1+\nu(1-B))/r$, which is $1$ if $B=1$ and $0$ otherwise.
For $2\leq h\leq k-1$ and
$\lambda=(a_1,\ldots,a_s)\in\mathcal P_h$, similar to the proof of Eq.
\eqref{eq Xlambda},
$$
|X_\lambda|=
\left|\left\{\mathbf c\in\mathbb F_r^s:
L_\lambda(\mathbf c)=1,\ Q_\lambda(\mathbf c)=B
\right\}\right|,
$$
where $L_\lambda(\mathbf c)=\sum\limits_{i=1}^sa_i c_i$ and
$Q_\lambda(\mathbf c)=\sum\limits_{i=1}^sa_i c_i^2$.
 Applying the Li--Wan sieve as in the
proof of Theorem~\ref{th Nf to X}, we obtain
\begin{equation}\label{eq:frstar-sieve}
	M_h=\frac{|\overline X|}{h!}
	=\sum_{\lambda\in\mathcal{P}_h}
	\frac{(-1)^{h-\ell(\lambda)}}{P_\lambda}|X_\lambda|.
\end{equation}
According to lemma \ref{lemma Stirling sum}, we have
\begin{equation}\label{eq:frstar-cycles}
	\sum_{\lambda\in\mathcal P_h}
	\frac{(-1)^{h-\ell(\lambda)}}{P_\lambda}r^{\ell(\lambda)}
	=\binom{r}{h}.
\end{equation}

\textbf{Case 1.}
If $p\nmid h$,
then $J_\lambda\ne\emptyset$ for every $\lambda=(a_1,a_2,\dots,a_s)\in\mathcal P_h$.
Note that $\sum\limits_{i=1}^s a_i=h$, it follows from Theorem~\ref{th XDtau} that $$\sum\limits_{\substack{\lambda\in\mathcal P_h, |J_\lambda|\ \text{even}}}
\frac{(-1)^{h-\ell(\lambda)}}{P_\lambda}
\left(|X_\lambda|-r^{\ell(\lambda)-2}\right)
=\frac{\chi(D_h)}{r}U_h$$ and $$	\sum\limits_{\substack{\lambda\in\mathcal P_h, |J_\lambda|\ \text{odd}}}
\frac{(-1)^{h-\ell(\lambda)}}{P_\lambda}
\left(|X_\lambda|-r^{\ell(\lambda)-2}\right)
=\frac{\nu(D_h)\chi(h)}{r}V_h.$$
By Eqs. \eqref{eq:frstar-sieve} and
\eqref{eq:frstar-cycles}, we have $$M_h=\frac{1}{r^2}\binom rh+
\frac{\chi(D_h)}r U_h+\frac{\nu(D_h)\chi(h)}r V_h.$$

\textbf{Case 2.}
If $p\mid h$, then by Theorem~\ref{th XDtau}, we have $|X_\lambda|=r^{\ell(\lambda)-2}$ if
$J_\lambda\ne\emptyset$, and $|X_\lambda|=0$ otherwise. The condition $J_\lambda=\emptyset$ holds if and only if there exists a unique $\mu\in\mathcal P_{h/p}$ such that $\lambda=p\mu$, where $p\mu$
is obtained by multiplying each part of $\mu$ by $p$. In this case,
$$
\ell(\lambda)=\ell(\mu),\quad
P_\lambda=p^{\ell(\mu)}P_\mu,\quad
(-1)^{h-\ell(\lambda)}=(-1)^{h/p-\ell(\mu)},
$$
where the last equality follows from the fact that $p$ is odd.
Thus, it follows from Eqs. \eqref{eq:frstar-sieve} and \eqref{eq:frstar-cycles} that
\begin{align*}
M_h
&=\sum_{\lambda\in\mathcal{P}_h, J_{\lambda}\neq \emptyset}\frac{(-1)^{h-\ell(\lambda)}}{P_\lambda}r^{\ell(\lambda)-2}\\
	&=\frac1{r^2}\binom rh-
	\sum_{\substack{\lambda\in\mathcal P_h, J_\lambda=\emptyset}}
	\frac{(-1)^{h-\ell(\lambda)}}{P_\lambda}r^{\ell(\lambda)-2}\\
	&=\frac1{r^2}\binom rh-\frac1{r^2}
	\sum_{\mu\in\mathcal P_{h/p}}
	\frac{(-1)^{h/p-\ell(\mu)}}{P_\mu}
	\left(\frac rp\right)^{\ell(\mu)}\\
	&=\frac1{r^2}\left(\binom rh-\binom{r/p}{h/p}\right).
\end{align*}
This completes the proof.	
\end{proof}	
\begin{theorem}\label{cor:frstar-weight}
	Suppose that $q=r^2$, where $r=p^m$ and $p$ is an
	odd prime. Let
	$C=\mathrm{TGRL}_{k,k-2}(\mathbb F_r^*,\mathbf{1},
	\delta,\eta)$ be an $[r+1,k,r+1-k]$ NMDS code over
	$\mathbb F_q$, where $3\leq k\leq r-4$,
	$\delta\in\mathbb F_q^*$ and
	$\eta\in\mathbb F_q\setminus\mathbb F_r$.
	Write $k-1=ap+b$, where $0\leq b<p$.
	Then
	\begin{align*}
		A_{r+1-k}
		=\frac{q-1}{q}
		\left(\binom{r-1}{k-1}
		-(-1)^b\binom{\frac{r}{p}-1}{a}\right)
		+\frac{q-1}{r}
		\sum_{\substack{1\leq h\leq k-1, p\nmid h}}
		(-1)^{k-1-h}
		\left(\chi(D_h)U_h+
		\nu(D_h)\chi(h)V_h\right),
	\end{align*}
	where $D_h$, $U_h$, $V_h$, $\chi$ and $\nu$ are
	defined as in Theorem~\ref{th:frstar-count}.
	Furthermore, the weight distributions of $C$ and
	$C^\perp$ are determined by $A_{r+1-k}$ and
	Lemma~\ref{lemma hengdengshi}.
\end{theorem}
\begin{proof}
By the identity $\sum\limits_{j=0}^{t}(-1)^{t-j}\binom nj=\binom{n-1}{t}$, we have $
\sum\limits_{h=1}^{k-1}(-1)^{k-1-h}\binom rh
=\binom{r-1}{k-1}-(-1)^{k-1}.$	Since $p$ is odd and $k-1=ap+b$, we also have
\begin{align*}
	\sum_{\substack{1\leq h\leq k-1, p\mid h}}
	(-1)^{k-1-h}\binom{r/p}{h/p}
	&=\sum_{j=1}^{a}(-1)^{k-1-pj}\binom{r/p}{j}
	=(-1)^b\binom{r/p-1}{a}-(-1)^{k-1}.
\end{align*}
By Theorems \ref{th:frstar-nmds} and
\ref{th:frstar-count} , we have
\begin{equation}
\begin{aligned}
A_{r+1-k}
&=(q-1)\sum\limits_{h=1}^{k-1}(-1)^{k-1-h}M_h	\\
&=\frac{(q-1)}{q}\sum\limits_{h=1}^{k-1}(-1)^{k-1-h}\binom{r}{h}-\frac{(q-1)}{q}\sum\limits_{1\leq h\leq k-1,p\mid h}(-1)^{k-1-h}\binom{r/p}{h/p}\\
&+\frac{q-1}{r}
\sum_{\substack{1\leq h\leq k-1, p\nmid h}}
(-1)^{k-1-h}
\left(\chi(D_h)U_h+
\nu(D_h)\chi(h)V_h\right)\\
&=\frac{q-1}{q}
\left(\binom{r-1}{k-1}
-(-1)^b\binom{\frac{r}{p}-1}{a}\right)
+\frac{q-1}{r}
\sum_{\substack{1\leq h\leq k-1, p\nmid h}}
(-1)^{k-1-h}
\left(\chi(D_h)U_h+
\nu(D_h)\chi(h)V_h\right)
\end{aligned}
\end{equation} 
This completes the proof.
\end{proof}

\begin{example}
Let $r=9$, $q=81$ and $k=4$. Write
$\mathbb F_9=\mathbb F_3(\omega)$, where $\omega^2=-1$.
Choose $\eta\in\mathbb F_{81}\setminus\mathbb F_9$
and $\delta=(1+\eta)^{-1}$.
Then $u_1=u_2=1$ and $B=1$.
For $E=\{1+\omega,1-\omega,2\}\subseteq\mathbb F_9^*$,
 we have $\sigma_1(E)=1$ and $\sigma_2(E)=0$. Thus,
$$
f(E)=1-\delta(1+\eta)=0.
$$
Since $\eta\notin\mathbb F_9$, we obtain that $\mathrm{TGRL}_{4,2}(\mathbb F_9^*, \mathbf{1},\delta,\eta)$ is a $[10,4,6]$ NMDS code over $\mathbb F_{81}$.
	
	Since $k-1=3$, we have $a=1$ and $b=0$.
	Note that $\chi(-1)=\chi(2)=1$.
	For $h=1$, we have $\mathcal P_1=\{(1)\}$,
	which gives $U_1=0$ and $V_1=1$.
	For $h=2$, we have
	$\mathcal P_2=\{(1,1),(2)\}$, which gives
	\[
	U_2=\frac{\chi(-1)}{2}\cdot9=\frac92,
	\qquad
	V_2=-\frac{\chi(2)}{2}=-\frac12.
	\]
	Moreover, $D_1=0$ and $D_2=-1$. By
	Theorem \ref{cor:frstar-weight}, we obtain
	\begin{align*}
		A_6
		&=\frac{80}{81}
		\left(\binom83-\binom21\right)
		+\frac{80}{9}
		\left(8-\frac92-\frac12\right)
		=80.
	\end{align*}
	By Lemma~\ref{lemma hengdengshi}, the weight
	enumerator of $C$ is
	\begin{align*}
		W_C(z)
		&=1+80z^6+9280z^7+266880z^8+4752480z^9+38018000z^{10},\\
		W_{C^\perp}(z)&=1+80z^4+19680z^5+1278000z^6+58462400z^7
		+1753849200z^8+31179547520z^9+249436379600z^{10}.
	\end{align*}
\end{example}
\section{Conclusion}
In this paper, we study twisted generalized Roth–Lempel (TGRL) codes, a family of non-RS codes obtained by introducing twists into the polynomial space of GRL codes. We present a parity-check matrix for TGRL codes and prove that both TGRL codes and their dual codes have Singleton defect at most $2$ for $l=k-2$ or $l=k-1$.
We further investigate Euclidean self-orthogonality and show that a TGRL code can be Euclidean self-orthogonal only when $l=k-2$. In this case, we establish a necessary and sufficient condition for these codes to be Euclidean self-orthogonal and construct families of MDS Euclidean self-orthogonal TGRL codes with length up to $\sqrt{q}+2$. This property distinguishes TGRL codes from classical Roth–Lempel codes, which cannot be Euclidean self-orthogonality.

For $l=k-2$ with $\eta\notin A_k^{\prime}\cup A_{k-1}^{\prime}$, we reduce the NMDS characterization of TGRL codes to an existence problem for subsets of $\mathbb{F}_q$. If no such subset exists, then the corresponding TGRL code is MDS. By applying the Li–Wan distinct coordinate sieve together with exponential sums, we explicitly determine the weight distributions of these NMDS TGRL codes. For other $l$, the weight distributions can be determined similarly via our approach. 
Another direction for future research is to study the Hermitian self-orthogonality of TGRL codes and their applications to quantum codes.



\begin{thebibliography}{11}
\bibliographystyle{IEEEtran}
\bibitem{SB-2015}
S. Ball, \emph{Finite Geometry and Combinatorial Applications},
London Mathematical Society Student Texts, vol. 82. Cambridge, U.K.: Cambridge University Press, 2015.

\bibitem{BeelenP-2018}
P. Beelen, M. Bossert, S. Puchinger and J. Rosenkilde, ``Structural properties of twisted Reed-Solomon codes with applications to cryptography," in \emph{Proc. IEEE Int. Symp. Inf. Theory (ISIT)}, pp. 946-950, 2018.	

\bibitem{PB-SP-2017} 
P. Beelen, S. Puchinger and J. R. Nielsen, ``Twisted
Reed-Solomon codes," in \emph{Proc. IEEE Int. Symp. Inf. Theory (ISIT)}, pp. 336–340, 2017.

\bibitem{VRC-CH-2011}
V. R. Cadambe, C. Huang and J. Li, ``Permutation code: Optimal exactrepair of a single failed node in MDS code based distributed storage systems," in \emph{Proc. IEEE Int. Symp. Inf. Theory (ISIT)}, pp. 1225-1229, 2011.

\bibitem{DS-1995} 
S. Dodunekov and I. Landgev, ``On near-MDS codes," \emph{J.Geometry}, vol. 54, nos. 1-2, pp. 30-43, 1995.

\bibitem{FLLL20}
X. Fang, K. Lebed, H. Liu and J. Luo, ``New MDS Euclidean self-dual codes over finite fields of odd characteristic,"  \emph{Des., Codes Cryptogr.}, vol. 59, no. 6, pp. 1127-1138, 2020.

\bibitem{GH-ZJ-2024}
H. Gu and J. Zhang, ``On twisted generalized Reed-Solomon codes with $\ell$ twists," \emph{IEEE Trans. Inf. Theory}, vol. 70, no. 1, pp. 145-153, 2024.

\bibitem{HD-FC-2023}
D. Han and C. Fan, ``Roth-Lempel NMDS codes of non-elliptic-curve type," \emph{IEEE Trans. Inform. Theory}, vol. 69, no. 9, pp. 5670-5675, 2023.

\bibitem{HeB-LiaoQY-2023}
B. He and Q. Liao, ``The error-correcting pair for TGRS codes," \emph{Discrete Math.}, vol. 346, no. 9, Art. no. 113497, 2023.

\bibitem{HB-LQY-2024}
B. He and Q. Liao, ``The properties and the error-correcting pair for lengthened GRS codes," \emph{Des. Codes Cryptogr.}, vol. 92, pp. 211-225, 2024.

\bibitem{HuZ-2025}
Z. Hu, L. Wang, N. Li, X. Zeng and X. Tang, ``On $(\mathcal{L},\mathcal{P})$-Twisted Generalized Reed-Solomon codes,'' \emph{IEEE Trans. Inform. Theory}, vol. 71, no. 11, pp. 8414-8428, 2025.

\bibitem{HD-YQ-2022}
D. Huang, Q. Yue, Y. Niu and X.Li,  ``MDS or NMDS self-dual codes from twisted generalized Reed-Solomon codes,'' \emph{Des. Codes Cryptogr.}, vol. 89, no. 9, pp. 2195-2209, 2022.

\bibitem{HanD-ZhangH-2023}
D. Han and H. Zhang, ``Explicit constructions of NMDS self-dual codes,''
\emph{Des. Codes Cryptogr.}, vol. 92, no. 11, pp. 3573--3585, 2024.

\bibitem{Lei-Gu-Zhang}
H. Lei, H. Gu, J. Zhang and H. Zhou, ``On Twisted Roth-Lempel Codes,'' arXiv:2609.17304, 2026.

\bibitem{LeiHY-GuHJ-ZhangJ}
H. Lei, H. Gu, and J. Zhang, ``Maximal hull dimensions
of a class of twisted Roth--Lempel codes under monomial
equivalence,'' arXiv:2611.40987, 2026.

\bibitem{Liang-Huang-Liao-2026}
Z. Liang, D. Huang, Q. Liao, C. Fan and Z. Zhou, ``Non-GRS type Euclidean and Hermitian LCD codes and their applications for EAQECCs,'' arXiv:2603.16187, 2026.

\bibitem{Li-Jiang-Liu-2025}
F. Li, R. Jiang and Y. Liu, ``New MDS and self-dual generalized Roth-Lempel codes as well as their deep holes,'' \emph{Des. Codes Cryptogr.}, vol. 93, no. 11, pp. 5079–5096, 2025.

\bibitem{Liang-Liao-2026-FFA}
Z. Liang and Q. Liao, ``Two of NMDS codes from Roth-Lempel codes,'' \emph{Finite Fields Their Appl.}, vol. 111, Art. no. 102779, 2026.

\bibitem{Liang-Liao-2026-DM} 
Z. Liang and Q. Liao,``The extended code for a class of generalized Roth-Lempel codes and their properties," \emph{Discrete Math.}, vol. 349, no. 8, Art. no. 115084, 2026.

\bibitem{LiuH-LiuS-2021}
H. Liu and S. Liu, ``Construction of MDS twisted Reed-Solomon codes and LCD MDS codes,'' \emph{Des. Codes Cryptogr.}, vol. 89, no. 9, pp. 2051–2065, 2021.

\bibitem{Lidl-Nie-1996}
R. Lidl and H. Niederreiter, \emph{Finite Fields}, 2nd ed. Cambridge, U.K.:
Cambridge Univ. Press, 1996.

\bibitem{LavauzelleJ-2020}
J. Lavauzelle and J. Renner, ``Cryptanalysis of a system based on twisted Reed-Solomon codes,'' \emph{Des. Codes Cryptogr.}, vol. 88, no. 7, pp. 1285-1300, 2020.


\bibitem{LI-RA-2015}
I. Landjev and A. Rousseva, ``The main conjecture for near-MDS codes," in \emph{Proc. 9th Int. Workshop Coding Cryptogr.}, Paris, France, pp.1-8, 2015.

\bibitem{Liu-Wu_Cheng-Zhou-2026}
Q. Liu, X. Wu, Y. Cheng and H. Zhou, ``Generalized Roth–Lempel codes: Nmds characterization, Hermitian selforthogonality, and quantum constructions," arXiv:2604.11350, 2026.

\bibitem{Liang-Wan-Liao-2026}
Z. Liang, Y. Wan and Q. Liao, ``On a class of generalized Roth-Lempel codes," arXiv:2506.03874v3, 2026.

\bibitem{LJY-WDQ-2010}
J. Li and D. Wan, ``A new sieve for distinct coordinate counting," \emph{Sci. China Math.}, vol. 53, no.9, pp. 2351-2362, 2010. 

\bibitem{LiY-ZhuSX-2025}
Y. Li, S. Zhu and Z. Sun,``Covering radii and deep holes of two classes of extended twisted GRS codes and their applications," \emph{IEEE Trans. Inform. Theory}, vol. 71, no. 5, pp. 3516-3530, 2025.

\bibitem{LiY-ZhuS-2024}
Y. Li and S. Zhu, ``New non-GRS type MDS codes and NMDS codes," arXiv:2401.04360, 2024.

\bibitem{Roth-Lempel-1989}
R. M. Roth and A. Lempel, ``A construction of non-Reed-Solomon type MDS codes," \emph{IEEE Trans. Inform. Theory}, vol. 35, no. 3, pp. 655–657, 1989.

\bibitem{SDE-VZ-2018} 
D. E. Simos and Z. Varbanov, ``MDS codes, NMDS codes and their secret-sharing schemes," 18th International Conference on Applications of Computer Algebra, Sofia, 2018.

\bibitem{SuiJ-YueQ-2022}
J. Sui, Q. Yue, X. Li and D. Huang D, ``MDS, near-MDS or 2-MDS self-dual codes via twisted generalized Reed-Solomon codes," \emph{IEEE Trans. Inf. Theory}, vol. 68, no. 12, pp. 7832–7841, 2022.

\bibitem{SJ-ZX-2022}
J. Sui, X. Zhu and X. Shi, ``MDS and near-MDS codes via twisted Reed-Solomon codes," \emph{Des. Codes Cryptogr.}, vol. 90, pp. 1937–1958, 2022.

\bibitem{SRP-1997}
R. P. Stanley, \emph{Enumerative Combinatorics}, vol. 1.
Cambridge, U.K.: Cambridge Univ. Press, 1997.

\bibitem{TA-RB-2018}
A. Thomas and B. Rajan, ``Binary informed source codes and index codes using certain near-MDS codes," \emph{IEEE Trans. Commun.}, vol. 66, no. 5, pp. 2181-2190, 2018.

\bibitem{WuY-2021}
Y. Wu, J.Y. Hyun and Y. Lee, ``New LCD MDS codes of non-Reed-Solomon type," \emph{IEEE Trans. Inform. Theory}, vol. 67, no. 8, pp. 5069–5078, 2021.

\bibitem{Wu-Liu-Chen-Zhou-2026}
X. Wu, Q. Liu, Y. Chen and H. Zhou,``Galois hulls of generalized Roth-Lempel codes and their applications to EAQECCs," arXiv:2609.20453, 2026.

\bibitem{XHL-ZHY-2026}
H. Xu and H. Zhou, ``Analysis of Roth-Lempel codes," \emph{IEEE Trans. Inform. Theory}, vol. 72, no. 1, PP. 246-252, 2026.

\bibitem{YanQ-2024}
Q. Yan and J. Zhou, ``Mutually disjoint Steiner systems from BCH codes," \emph{Des. Codes Cryptogr.}, vol. 92, no. 4, pp. 885-907, 2024.

\bibitem{YangS-WangJL-WuYS}
S. Yang, J. Wang and Y. Wu, ``Two classes of twisted generalized Reed-Solomon
codes with two twists," \emph{Finite Fields Their Appl.}, vol. 104, Art. no. 102595, 2025.

\bibitem{ZhuC-LiaoQY-2023}
C. Zhu, Q. Liao, ``The (+)-extended twisted generalized Reed-Solomon code," \emph{Discrete Math.}, vol. 347, no. 2, pp. 113749, 2024.

\bibitem{ZWXL-2009}
Y. Zhou, F. Wang, Y. Xin, S. Luo, S. Qing and Y. Yang, ``A secret sharing scheme based on near-MDS codes,'' in \emph{Proc. IEEE Int. Conf. Netw. Infrastructure Digit. Content}, Beijing, China, pp. 833-836, 2009.


\end{thebibliography}
\end{document}